%% file: umcs.tex
\let\latexarabic\arabic
\documentclass{biometrika}
\let\arabic\latexarabic

\usepackage{amsmath}
\usepackage{mathtools}

\usepackage{newtxtext}
\usepackage[subscriptcorrection]{newtxmath}

\usepackage{dsfont}

\graphicspath{{./art/}}

\usepackage{subcaption}
\usepackage{booktabs}
\usepackage{hyperref}
\hypersetup{
    colorlinks=true,
    allcolors=blue
}
\usepackage{algorithm}
\usepackage[noend]{algpseudocode}
\algdef{SE}[DOWHILE]{Do}{doWhile}{\algorithmicdo}[1]{\algorithmicwhile\ #1}%

\DeclareMathOperator*{\argmin}{argmin}

\def\AIC{\textsc{aic}}
\def\T{{ \mathrm{\scriptscriptstyle T} }}
\def\v{{\varepsilon}}

\begin{document}

%


\input macros.tex

\renewcommand{\Dto}{\xrightarrow{d}}
\renewcommand{\Deq}{\overset{d}{=}}
\title{Model confidence sets via universal inference}

%
\author{T. TSE}
\affil{Department of Statistical Sciences, University of Toronto, Canada \email{timmy.tse@utoronto.ca}}

%
%
%

\maketitle
\thispagestyle{empty}

\begin{abstract}
We propose universal model confidence sets (UMCS) with
simultaneous finite-sample coverage of all correctly specified
candidate families, using independent training and evaluation
samples without standard likelihood regularity assumptions.
For fixed candidate collections, we establish exclusion and,
at suitably vanishing significance levels, set consistency;
regular-model limits yield an Akaike-related complexity
adjustment.
In irregular examples with boundary parameters and bounded
likelihood separation, UMCS retains only the correct family
while two standard Akaike-based procedures retain either only a
misspecified family or both families, each with probability tending to one.
We give finite-sample bounds for this separation and an
i.i.d. restriction on opposing singleton limits.
To reduce conservative retention, we study a quasi-reverse
information projection refinement. For Gaussian families
with unknown mean and a scalar multiplier of a known
covariance matrix, a quadratic-margin condition ensures
$e$-validity under convex mean--variance constraints.
Exponential-family counterexamples show that parameter-space
convexity alone is insufficient.
Closed testing of suitable
intersection refinements gives simultaneous coverage while
retaining no more candidates than UMCS.
Gaussian regression simulations show that closure preserves
much of the projection improvement, although conservativeness
remains. A right-censored survival example illustrates how
boundary behaviour and follow-up design affect discrimination.
\end{abstract}


\section{Introduction}

Selecting a single statistical model can obscure uncertainty about
which candidate families adequately describe the generating
distribution. Model confidence sets represent this uncertainty by
retaining a collection of candidates. We target simultaneous
retention of all correctly specified candidate families and
exclusion of misspecified ones.
We introduce universal model confidence sets (UMCS), whose
simultaneous finite-sample coverage does not require standard
likelihood regularity or nesting assumptions.

Existing approaches differ in their inferential targets and
calibration. The procedures of \citet[Section~4.5]{book2004},
based on the Akaike information criterion (AIC), summarize
relative model support. \citet{Shimodaira1998} constructs
confidence sets for a model minimizing expected AIC by
accounting for sampling variability in AIC differences.
\citet{https://doi.org/10.3982/ECTA5771} target models with
optimal expected performance under a specified loss, while
\citet{Lei2020} develops cross-validation confidence sets
based on comparisons of predictive risk.
\citet{ArnoldEtAl2026SequentialMCS} use $e$-processes and
confidence sequences for sequential model confidence sets
with time-uniform guarantees for superior forecasters under
conditional expected losses.

For regression-model adequacy,
\citet{doi:10.1073/pnas.1703764114} advocate reporting sets
of simple models compatible with the data after preliminary
variable reduction.
\citet{BatteyRasinesTang2026} develop post-reduction
model-adequacy tests using sufficiency and ancillarity
separations.
Other approaches include $F$- and likelihood ratio testing
\citep{9d64ee27-57e3-3f61-9bf4-fc3e0e317bd6,Zheng2017ModelSC},
bootstrap-based make-a-cut \citep{liulijiang}, and model
confidence bounds \citep{https://doi.org/10.1111/biom.13024}.

\citet{CecilMentch2025} develop confidence sets for model
classes attaining optimal risk, including a universal inference
construction under exponential-moment conditions. Their main
guarantees concern individual optimal classes, with
simultaneous coverage discussed separately. Under logarithmic
loss, this framework is closely related to inference on
correctly specified density families.

We construct UMCS based on
universal inference \citep{Wasserman16880}. We compare the evaluation
likelihood of a reference model selected and fitted on a training
subsample with each candidate's maximized evaluation likelihood.
A common upper bound for all correct candidates gives simultaneous
finite-sample coverage without a multiplicity correction. This
requires independent subsamples and well-defined joint likelihoods,
but neither nesting nor the usual likelihood regularity conditions
or bootstrap calibration.

For fixed candidate collections, correct-model limits under
regularity and nesting account for reference selection and connect
to split chi-square distributions \citep{10.1214/22-EJS2099}.
Smaller correct families need not be retained consistently at a
fixed significance level. Under weaker likelihood conditions
allowing nonnested candidates, we establish misspecified model
exclusion and full set consistency with a vanishing significance
level. The limiting laws also yield an AIC-like adjustment with
model-specific asymptotic coverage bounds.

Our AIC comparisons give sufficient conditions for opposing
singleton limits: UMCS isolates the correct family while AIC-based
procedures isolate a misspecified alternative. Under the stated
likelihood conditions, this is impossible for two fixed candidate
families specifying independent and identically distributed
(i.i.d.) observations. Bounded likelihood differences allow fixed
complexity penalties to remain influential as the sample size
increases.

To reduce conservative retention, we study a quasi-reverse
information projection (qRIPR) refinement of UMCS, denoted qRUMCS,
following \citet{https://doi.org/10.1002/sta4.570}. It retains no more
candidates than UMCS for the same split and reference density,
with individual-model coverage when the projected likelihood ratio
is conditionally $e$-valid for that family. For Gaussian families
with an unknown mean and a scalar multiplier of a known covariance
matrix, we give a quadratic-margin sufficient condition under convex
mean--variance constraints, including valid projections with a
smaller variance multiplier. Exponential-family
counterexamples show that parameter-space convexity alone is
insufficient.
We construct a closed projection refinement that permits selective use of valid intersection-family projections while preserving simultaneous finite-sample coverage and containment in baseline UMCS.

Gaussian regression simulations compare the refinements with
established methods, including $F$-testing. A right-censored survival example examines
how boundary behaviour and the amount and allocation of follow-up
affect model discrimination.

\section{Construction and finite-sample coverage}
\label{section_umcs_main}

We apply universal inference \citep{Wasserman16880} to a finite
collection of model families, using a common expectation bound
for simultaneous coverage of all correct families.

\subsection{Construction}
\label{section_prelim}
\label{section_umcs}

Let $\mathcal M=\{M_1,\ldots,M_K\}$, where
$M_k=\{P^k_\lambda:\lambda\in\Lambda_k\}$.
Split the observations into independent evaluation and training
subsamples, indexed by $\mathcal A$ and $\mathcal B$, respectively.
For $\mathcal S\in\{\mathcal A,\mathcal B\}$, let
$p^k_{\mathcal S}(\cdot;\lambda)$ denote the joint density of
$Y_{\mathcal S}$ under $P^k_\lambda$, and write
\[
  \ell^k_{\mathcal S}(\lambda)
  =\log p^k_{\mathcal S}(Y_{\mathcal S};\lambda),
  \qquad
  \widehat\lambda^k_{\mathcal S}
  \in\operatorname*{argmax}_{\lambda\in\Lambda_k}
       \ell^k_{\mathcal S}(\lambda).
\]
Here $\widehat\lambda^k_{\mathcal S}$ is a maximum likelihood
estimator (MLE). Use a common dominating measure for each subsample.
Assume well-defined, measurable fits and ratios, with each fit
a function of its own subsample alone.

Select a reference model using the training data,
\begin{equation}
  \widehat k_n
  \in\operatorname*{argmax}_{1\leq k\leq K}
       \ell^k_{\mathcal B}(\widehat\lambda^k_{\mathcal B}),
  \qquad
  q_{\mathcal B}(y)
  =p^{\widehat k_n}_{\mathcal A}
       (y;\widehat\lambda^{\widehat k_n}_{\mathcal B}),
  \label{eq:umcs-reference}
\end{equation}
using a fixed measurable rule to resolve ties.
For $k=1,\ldots,K$, the UMCS statistic compares the reference
density with the maximized evaluation likelihood:
$$
  T_n^{\mathrm{UMCS}}(k)
  =\dfrac{q_{\mathcal B}(Y_{\mathcal A})}
  {p^k_{\mathcal A}
       (Y_{\mathcal A};\widehat\lambda^k_{\mathcal A})}, \quad
  2\log T_n^{\mathrm{UMCS}}(k)
  =2\ell^{\widehat k_n}_{\mathcal A}
       (\widehat\lambda^{\widehat k_n}_{\mathcal B})
   -2\ell^k_{\mathcal A}(\widehat\lambda^k_{\mathcal A}).
$$
For $\alpha\in(0,1)$, define
\begin{equation*}
  \mathcal C_n^{\mathrm{UMCS}}(\alpha)
  =\left\{M_k\in\mathcal M:
      2\log T_n^{\mathrm{UMCS}}(k)
      \leq 2\log(1/\alpha)\right\}.
\end{equation*}
The selected reference model is always retained, since
$T_n^{\mathrm{UMCS}}(\widehat k_n)\leq1$.

\subsection{Simultaneous coverage}

Let $P$ be the true distribution and define
$\mathcal M_0=\{M_k\in\mathcal M:P\in M_k\}$.
A nonnegative statistic is an $e$-variable for $M_k$ if its
expectation is at most one under every $P\in M_k$.
Simultaneous coverage requires no multiplicity correction.

\begin{theorem}[Simultaneous coverage]
\label{thm_umcs_coverage}
Suppose that $\mathcal M_0\ne\varnothing$ and that
$Y_{\mathcal A}$ and $Y_{\mathcal B}$ are independent under $P$.
Then, for every $\alpha\in(0,1)$ and every sample size for which
the construction is defined,
\[
  P\{\mathcal M_0\subseteq
       \mathcal C_n^{\mathrm{UMCS}}(\alpha)\}
  \geq1-\alpha.
\]
\end{theorem}
The proof in Supplementary Section~\ref{proof_thm_umcs_coverage} bounds every correct model's statistic by a common reference-to-true evaluation density ratio, which is an $e$-variable conditional on the training data.
Appropriate joint likelihoods allow
nonidentical observations and dependence within either subsample;
independence between subsamples is required. Coverage holds for
any training-measurable reference density, whereas the asymptotic
results concern \eqref{eq:umcs-reference}.
\section{Large-sample properties}
\subsection{Coverage and model confidence set consistency}
\label{large_sample_properties}

Assume $Y_1,Y_2,\ldots\stackrel{\mathrm{iid}}{\sim}g$, fixed
$K$ and parameter dimensions, and $\mathcal M_0\ne\varnothing$.
Let $\mathcal A_n=\{1,\ldots,n_{\mathcal A}\}$ and
$\mathcal B_n=\{n_{\mathcal A}+1,\ldots,n\}$, with
$n_{\mathcal A}=\lfloor\gamma n\rfloor$, $\gamma\in(0,1)$;
suppress $n$ on these index sets.
For the correct-model limits only, assume a largest correct
family $M_{k_\star}$ containing every other correct candidate
as a regular submodel. Their dimensions are $p_\star$ and $p_k$.
Resolve training-likelihood ties by preferring inclusion-maximal
tied families, then by a fixed ordering.

For Proposition~\ref{prop_regular_correct_models}, assume the
nested-model regularity and integrability conditions in Supplementary
Section~\ref{regularity_conditions}. Uniform laws give convergence
of normalized maximized log likelihoods to their maximal expected
values \citep{5805f73c-4dfa-385e-bd6d-68424fb9f5be}, with a positive
Kullback--Leibler (KL) gap for every misspecified candidate.
Finiteness, nesting and the tie rule then imply
$\widehat k_n=k_\star$ eventually almost surely; see
Lemma~\ref{lemma_choose_correct} and Supplementary
Section~\ref{appendix_supporting_lemmas}.
The proposition thus accounts for reference selection when
recovering the fixed-reference null split chi-square law of
\citet{10.1214/22-EJS2099}.

\begin{proposition}[Correct-model limits]
\label{prop_regular_correct_models}
\label{thm_regular_correct_models}
\label{thm_one_correct_model}
\label{thm_multiple_correct_models}
Under the preceding assumptions, fix $M_k\in\mathcal M_0$ and
put $q_k=p_\star-p_k$ and $\rho=\gamma/(1-\gamma)$. Then
\begin{equation*}
  2\log T_n^{\mathrm{UMCS}}(k)
  \xrightarrow{d}
  L_k
  :=\|Z_{\mathcal A,[q_k]}\|^2
     -\|Z_{\mathcal A}-\sqrt{\rho}\,Z_{\mathcal B}\|^2,
\end{equation*}
where $Z_{\mathcal A}$ and $Z_{\mathcal B}$ are independent
$N_{p_\star}(0,I_{p_\star})$ vectors and $Z_{\mathcal A,[q_k]}$
comprises the first $q_k$ coordinates, with squared norm zero
when $q_k=0$. This is a marginal representation for each fixed
candidate. In particular,
\[
  2\log T_n^{\mathrm{UMCS}}(k_\star)
  \xrightarrow{d}
  -\dfrac{1}{1-\gamma}\chi^2_{p_\star}.
\]
\end{proposition}

The proof and an equivalent information-matrix representation
are in Supplementary Sections~\ref{proof_prop_regular_correct_models}
and~\ref{subsec:s23-matrix-representation}.
For a correct submodel with $q_k>0$, $L_k$ has a continuous
distribution with support $\mathbb R$. Hence, at any fixed
$\alpha\in(0,1)$,
\[
  P\{M_k\in\mathcal C_n^{\mathrm{UMCS}}(\alpha)\}
  \longrightarrow P\{L_k\leq2\log(1/\alpha)\}<1.
\]
Finite-sample coverage therefore does not generally imply
consistent retention of every correct family at a fixed level.

Exclusion and set consistency require only the per-candidate
likelihood conditions in Supplementary Section~\ref{regularity_conditions},
allowing nonnested correct candidates without a largest correct
family. For a misspecified candidate with single-observation density
$f_k(\cdot;\lambda)$, define
$\Delta_k=\inf_{\lambda\in\Lambda_k}
D_{\mathrm{KL}}\{g,f_k(\cdot;\lambda)\}>0$.

\begin{theorem}[Exclusion of misspecified models]
\label{thm_wrong_models}
Under the likelihood conditions for exclusion and
consistency in Supplementary
Section~\ref{regularity_conditions}, for each
$M_k\notin\mathcal M_0$,
\[
  \dfrac{1}{n}\log T_n^{\mathrm{UMCS}}(k)
  \xrightarrow{\mathrm{a.s.}}\gamma\Delta_k.
\]
\end{theorem}

The proof is in Supplementary Section~\ref{proof_thm_wrong_models}.
At fixed $\alpha$, eventual almost-sure exclusion of all misspecified
candidates and Theorem~\ref{thm_umcs_coverage} yield
\[
  \liminf_{n\to\infty}
  P\{\mathcal C_n^{\mathrm{UMCS}}(\alpha)=\mathcal M_0\}
  \geq1-\alpha.
\]
With one correct candidate, reference retention gives exact set
recovery with probability tending to one at fixed $\alpha$.
For multiple correct families, a shrinking significance level suffices.

\begin{corollary}[Model confidence set consistency]
\label{cor_confidence_set_consistency}
Under Theorem~\ref{thm_wrong_models}'s conditions, let
$\alpha_n\in(0,1)$ be deterministic with
$\alpha_n\longrightarrow0$ and $\log(1/\alpha_n)=o(n)$. Then
\[
  P\{\mathcal C_n^{\mathrm{UMCS}}(\alpha_n)=\mathcal M_0\}
  \longrightarrow1.
\]
\end{corollary}

The conditions make the probability of excluding a correct model
vanish while keeping the threshold below the linear evidence
growth against misspecified candidates; see Supplementary Section~\ref{proof_cor_confidence_set_consistency}
for the proof.

\subsection{Asymptotic calibration and AIC}
\label{sec_connection_to_aic}

The regular-model limit in
Proposition~\ref{prop_regular_correct_models} motivates a
dimension-dependent adjustment of UMCS. Write
$c_\gamma=\log\{(2-\gamma)/(1-\gamma)\}>0$.
Under the conditions of that proposition, the limiting statistic
for each fixed correct candidate $M_k$ satisfies
\begin{equation}
  E[\exp(L_k/2)]
  =\left(\dfrac{1-\gamma}{2-\gamma}\right)^{p_k/2}
  =\exp(-p_kc_\gamma/2).
  \label{eq:umcs-limiting-exp-moment}
\end{equation}
We therefore define the adjusted statistic
\begin{equation}
  2\log T_n^{\mathrm{UMCSpen}}(k)
  =2\log T_n^{\mathrm{UMCS}}(k)+p_kc_\gamma,
  \qquad k=1,\ldots,K,
  \label{penalized_umcs}
\end{equation}
and its corresponding set
\[
  \mathcal C_n^{\mathrm{UMCSpen}}(\alpha)
  =\left\{M_k\in\mathcal M:
      2\log T_n^{\mathrm{UMCSpen}}(k)
      \leq 2\log(1/\alpha)\right\}.
\]
Here $p_k$ counts all estimated parameters, including unknown
variance. We call the procedure UMCS-pen. For the same split,
reference and threshold,
$\mathcal C_n^{\mathrm{UMCSpen}}(\alpha)
\subseteq\mathcal C_n^{\mathrm{UMCS}}(\alpha)$.

For every fixed correct candidate covered by
Proposition~\ref{prop_regular_correct_models}, weak convergence
and Markov's inequality applied to the limiting distribution give
\begin{equation}
  \begin{aligned}
  \lim_{n\to\infty}
    P_g\{M_k\in\mathcal C_n^{\mathrm{UMCSpen}}(\alpha)\}
  &=P\{L_k+p_kc_\gamma\leq2\log(1/\alpha)\}\\
  &\geq1-\alpha.
  \end{aligned}
  \label{asymptotic_umcs_relation_aic}
\end{equation}
The derivation in Supplementary
Section~\ref{appendix_asymptotic_umcs_relation_aic} includes
$p_k=p_\star$. This asymptotic marginal bound need not be an
equality. We study UMCS-pen as a regular-model calibration
under Proposition~\ref{prop_regular_correct_models} and for
its algebraic connection with AIC. It does not inherit the
finite-sample simultaneous guarantee of
Theorem~\ref{thm_umcs_coverage}; coverage can fail in irregular
settings outside these assumptions.

AIC is $\mathrm{AIC}_k=-2\widehat\ell^k+2p_k$, where
$\widehat\ell^k$ is the full-sample maximized log likelihood
\citep{akaike1973information}. Its regular-model penalty corrects
optimism in estimating predictive performance, whereas the UMCS
adjustment follows from the limiting null exponential moment.

Since the reference log likelihood is common to all candidates,
ranking finite UMCS-pen scores gives
\begin{equation*}
  \operatorname*{argmin}_{1\leq k\leq K}
       2\log T_n^{\mathrm{UMCSpen}}(k)
  =\operatorname*{argmin}_{1\leq k\leq K}
       \left\{-2\ell_{\mathcal A}^k
       (\widehat\lambda_{\mathcal A}^k)+c_\gamma p_k\right\}.
\end{equation*}
This ranking identity is algebraic and does not require the
regularity or nesting assumptions used for the coverage
calibration. At
\begin{equation}
  \gamma_\star=\dfrac{e^2-2}{e^2-1}\approx0.8435,
  \label{aic_split_proportion}
\end{equation}
we have $c_{\gamma_\star}=2$. The complete ranking, including
ties, therefore agrees with AIC computed on the evaluation
subsample,
$\mathrm{AIC}_{\mathcal A}(k)
=-2\ell_{\mathcal A}^k(\widehat\lambda_{\mathcal A}^k)+2p_k$.
Agreement with full-sample AIC is not implied, and the ranking
identity does not identify the corresponding model confidence
sets. Section~\ref{section_umcs_versus_ba} develops the
connection with the ordinal AIC procedure of \citet{book2004}.

\section{Comparison with AIC-based model sets}
\label{section_umcs_versus_ba}

We compare UMCS with the AIC-based sets of \citet{book2004}.
UMCS targets families containing the generating distribution,
whereas AIC estimates relative expected out-of-sample KL discrepancy.
Our comparisons assess correct-model retention and misspecified-model
exclusion, not predictive accuracy. The regularity assumptions of
Section~\ref{large_sample_properties} are not imposed throughout.

Unless otherwise indicated, AIC is computed from the full sample.
For $k=1,\ldots,K$, define
\begin{equation*}
  \Delta\mathrm{AIC}_k=\mathrm{AIC}_k-\min_{1\leq j\leq K}\mathrm{AIC}_j,
  \qquad
  w_k=\dfrac{\exp(-\Delta\mathrm{AIC}_k/2)}
  {\sum_{j=1}^K\exp(-\Delta\mathrm{AIC}_j/2)}.
\end{equation*}
The cumulative Akaike-weight (CAW) rule retains the shortest
prefix of the models ordered by decreasing $w_k$ whose cumulative
weight is at least $1-\alpha$, resolving ties by a fixed ordering.
We denote this set by $\mathcal C_n^{\mathrm{CAW}}(\alpha)$.
The quantity $1-\alpha$ is a cumulative-weight target and does
not itself establish frequentist coverage of correct model families.
The ordinal AIC rule is
\[
  \mathcal C_n^{\mathrm{ordinal}}(c)
  =\{M_k\in\mathcal M:\Delta\mathrm{AIC}_k\leq c\},\qquad c>0.
\]
An evidence-ratio rule retaining models with
$w_k/\max_jw_j=\exp(-\Delta\mathrm{AIC}_k/2)\geq\tau$, for
$\tau\in(0,1)$, is the same ordinal rule with
$c=2\log(1/\tau)$. We therefore focus on CAW and ordinal AIC.

At the split proportion \eqref{aic_split_proportion},
\eqref{penalized_umcs} differs from evaluation-sample AIC by a
common term. Writing
$\Delta\mathrm{AIC}_{\mathcal A}(k)
=\mathrm{AIC}_{\mathcal A}(k)-\min_j\mathrm{AIC}_{\mathcal A}(j)$,
for finite log likelihoods we obtain
\[
  \mathcal C_n^{\mathrm{UMCSpen}}(\alpha)
  =\{M_k\in\mathcal M:
       \Delta\mathrm{AIC}_{\mathcal A}(k)\leq c_n^\star\},
  \qquad
  c_n^\star=2\log(1/\alpha)
       -\min_j2\log T_n^{\mathrm{UMCSpen}}(j).
\]
Thus UMCS-pen is an ordinal-AIC rule on $\mathcal A$ with a
cutoff determined by both subsamples, possibly negative (an empty set).

\begin{example}[Bounded likelihood separation]
\label{example_umcs_better_than_ba}
Consider observations $Y_i=(X_i,B_{i1},\ldots,B_{i4})$ and
two candidate families $\mathcal M=\{M_1,M_2\}$. Under $M_1$,
$X_i\stackrel{\mathrm{iid}}{\sim}N(0,1)$ and
$B_{ij}\sim\mathrm{Bernoulli}(\theta_j)$, where all binary
variables are mutually independent and independent of the $X_i$.
The four parameters $\theta_j\in[0,1]$ are unknown, so $p_1=4$.
The true distribution has $\theta_1=\cdots=\theta_4=0$.
Under $M_2$, draw a single latent variable $H$ for the entire
dataset, with $P(H=0)=e^{-4}$ and $P(H=1)=1-e^{-4}$, and let
$X_i\mid H\stackrel{\mathrm{iid}}{\sim}N(H,1)$ and
$B_{ij}=0$ almost surely. This model has no unknown parameters,
so $p_2=0$. Its likelihood averages the two Gaussian product
densities over the single shared latent variable $H$.

For a subset $\mathcal S$ of observations, put
\[
  R_{\mathcal S}=e^{-4}+(1-e^{-4})
       \exp\left\{\sum_{i\in\mathcal S}X_i
                          -\dfrac{|\mathcal S|}{2}\right\}.
\]
Write $\widehat\ell_{\mathcal S}^{\,k}
=\ell_{\mathcal S}^k(\widehat\lambda_{\mathcal S}^k)$.
Under the true distribution, all binary observations are zero
and $\widehat\ell_{\mathcal S}^{\,2}
-\widehat\ell_{\mathcal S}^{\,1}=\log R_{\mathcal S}$.
For $n=2N$, take $\mathcal A=\{1,\ldots,N\}$ and
$\mathcal B=\{N+1,\ldots,2N\}$. The strong law gives
$R_{\mathcal S}\to e^{-4}$ almost surely for the full sample
and for either half. Consequently,
\[
  \mathrm{AIC}_1-\mathrm{AIC}_2
  =8+2\log R_{\{1,\ldots,n\}}
  \xrightarrow{\mathrm{a.s.}}0,
  \qquad w_1,w_2\xrightarrow{\mathrm{a.s.}}\dfrac12.
\]
Both ordinal AIC with any fixed $c>0$ and CAW with target
$0.95$ therefore retain both candidates eventually almost surely.

The training log-likelihood advantage of $M_1$ is
$-\log R_{\mathcal B}\to4$ almost surely, so UMCS eventually
selects $M_1$ as reference. Its fitted Bernoulli parameters are
zero, and hence, on this selection event,
\[
  2\log T_n^{\mathrm{UMCS}}(2)
  =-2\log R_{\mathcal A}
  \xrightarrow{\mathrm{a.s.}}8>2\log20.
\]
Thus, almost surely for all sufficiently large even $n$,
\[
  \mathcal C_n^{\mathrm{CAW}}(0.05)
  =\mathcal C_n^{\mathrm{ordinal}}(c)=\mathcal M,
  \qquad
  \mathcal C_n^{\mathrm{UMCS}}(0.05)=\{M_1\}.
\]

Under $M_2$, the shared $H$ induces dependence between the
subsamples, so Theorem~\ref{thm_umcs_coverage} does not directly
apply at that model. A separate argument in Supplementary
Section~\ref{justify_dependence_in_example} establishes the
finite-sample coverage guarantee under $M_2$ for this example.
Under $M_1$, the subsamples are independent and the theorem applies.
\end{example}


This example highlights a central advantage of UMCS: it can
retain the correct family and exclude a misspecified competitor
in irregular settings where AIC-based model sets fail to
distinguish between them. Boundary behaviour and bounded
likelihood separation play distinct roles. At the true boundary
parameter, the Bernoulli success probabilities are estimated
exactly at zero, yet each contributes to the nominal AIC
penalty. Additional such coordinates would increase this
penalty without changing the maximized likelihood. The
limitations of the usual parameter-count correction at
boundaries and singularities also motivate generalized
criteria such as that of
\citet{mitchell2022generalizedaicmodelssingularities}.

The second feature is that $M_2$ assigns fixed mixture mass
$e^{-4}$ to the joint law generating the Gaussian observations
under the true parameter.
The full-sample maximized log-likelihood advantage of \(M_1\) over \(M_2\) consequently converges to 4, so the fixed AIC complexity penalty against \(M_1\) remains consequential as the sample size increases.
This bounded likelihood separation is nevertheless
sufficient for UMCS at the specified significance level.
Since the training-sample estimates of the Bernoulli
parameters equal their true boundary values almost surely,
there is no loss of evaluation likelihood due to reference
parameter estimation. Consequently,
$\log T_n^{\mathrm{UMCS}}(2)$ converges almost surely to
$4>\log20$, ensuring eventual exclusion of $M_2$.
UMCS therefore
eventually retains only the correct family, whereas the
AIC-based sets retain both candidates, almost surely.
Under the positive KL separation and likelihood conditions
of Section~\ref{large_sample_properties}, the maximized
log-likelihood advantage instead grows linearly with sample
size. The example thus identifies a setting in which
UMCS can exploit finite likelihood evidence for model-family
discrimination even when a parameter-count penalty prevents
the AIC-based sets from doing so.

The next result quantifies a stronger separation: UMCS may
retain only the correct family while both AIC-based rules
retain only the misspecified family. It gives a finite-sample
lower bound on the probability of this event in terms of
the training, evaluation and full-sample likelihood contrasts.

\begin{proposition}[A finite-sample bound for opposing singleton sets]
\label{sufficient_conditions_for_umcs_better}
Let $\mathcal M=\{M_1,M_2\}$ be fixed, with $M_1$ correctly
specified, $M_2$ misspecified, and parameter counts $p_1,p_2$.
Assume that the likelihood fits, reference selection and the
following contrasts are measurable and well defined. Put
$d=p_1-p_2$ and define
$$
 G_n=\widehat\ell^{\,1}-\widehat\ell^{\,2}, \quad
 B_n=\widehat\ell_{\mathcal B}^{\,1}
          -\widehat\ell_{\mathcal B}^{\,2}, \quad
 W_n=\ell_{\mathcal A}^{1}
           (\widehat\lambda_{\mathcal B}^{1})
          -\widehat\ell_{\mathcal A}^{\,2}.
$$
The cross-evaluation contrast $W_n=-\infty$ is allowed when the
training fit assigns zero likelihood to the evaluation observations.
For deterministic $\alpha_n\in(0,1)$ and $c_n>0$, write
\[
 \tau_n=\log(1/\alpha_n),\qquad
 \kappa_n=\max\left\{
     \dfrac{c_n}{2},\log\dfrac{1-\alpha_n}{\alpha_n}
     \right\},
\]
and let $\mathcal O_n$ denote the event
\[
\left\{
 \mathcal C_n^{\mathrm{UMCS}}(\alpha_n)=\{M_1\},\quad
 \mathcal C_n^{\mathrm{ordinal}}(c_n)
 =\mathcal C_n^{\mathrm{CAW}}(\alpha_n)=\{M_2\}
\right\}.
\]
Then
\[
 \{B_n>0,\ W_n>\tau_n,\ G_n<d-\kappa_n\}
 \subseteq\mathcal O_n,
\]
and, with $x_+=\max\{x,0\}$,
\begin{equation}
\begin{aligned}
 P(\mathcal O_n)
 &\ge P\{B_n>0,\ W_n>\tau_n,\ G_n<d-\kappa_n\}\\
 &\ge\left[
 1-P(B_n\le0)-P(W_n\le\tau_n)
       -P(G_n\ge d-\kappa_n)
 \right]_+.
\end{aligned}
\label{eq:opposition-finite-bound}
\end{equation}
No independence or identical-distribution assumption is needed
for this comparison bound.
\end{proposition}

Opposing singleton sets occur with probability tending to one
when the three failure probabilities in \eqref{eq:opposition-finite-bound}
vanish. At fixed levels, this includes convergence to constants
with strict margins or marginal convergence in distribution to
random limits satisfying those margins almost surely; see
Supplementary Section~\ref{sec:opposition-random-limits}.

Under i.i.d. product likelihoods, a quantitative relation instead
links UMCS success to AIC-based selection on an enlarged sample.

\begin{theorem}[A quantitative restriction on opposing singleton sets]
\label{impossible_separation}
Let $\mathcal M=\{M_1,M_2\}$ consist of two fixed candidate
families with fixed parameter counts and product likelihoods
\[
 p_{\mathcal S}^k(y_{\mathcal S};\lambda)
 =\prod_{i\in\mathcal S}f_k(y_i;\lambda),\qquad k=1,2.
\]
Suppose $Y_1,Y_2,\ldots\stackrel{\mathrm{iid}}{\sim}P$, where
$P\in M_1\setminus M_2$. Assume that the relevant maximized
log likelihoods are finite and attained and that the UMCS
construction uses measurable fits and a fixed training-based
tie rule. Use deterministic training and evaluation sizes
$b_n,a_n\ge1$, with $a_n+b_n=n$, and apply the same fitting
and tie rules to every pair of blocks of these sizes.

Fix $\alpha,\beta\in(0,1)$ and $c>0$, where $\alpha$ is the
UMCS significance level and $1-\beta$ is the CAW weight target.
Write
\[
 \pi_n=P\{\mathcal C_n^{\mathrm{UMCS}}(\alpha)=\{M_1\}\},
 \qquad d=p_1-p_2,
 \qquad
 \kappa_{\beta,c}=\max\left\{
     \dfrac c2,\log\dfrac{1-\beta}{\beta}
     \right\}.
\]
Choose a fixed integer $j\ge1$ such that
\begin{equation}
 j\log(1/\alpha)-d>\kappa_{\beta,c},
 \label{eq:iid-block-threshold}
\end{equation}
and put $m_n=b_n+ja_n$. Then, at every sample size for which
the required fits are defined,
\begin{equation}
 P\left\{
   \mathcal C_{m_n}^{\mathrm{ordinal}}(c)
   =\mathcal C_{m_n}^{\mathrm{CAW}}(\beta)=\{M_1\}
   \right\}\ge\pi_n^j.
 \label{eq:iid-quantitative-bound}
\end{equation}
Consequently, for either of these AIC-based procedures,
\[
 P\{\mathcal C_{m_n}^{\mathrm{BA}}=\{M_2\}\}
 \le1-\pi_n^j.
\]
In particular, if
$P\{\mathcal C_m^{\mathrm{BA}}=\{M_2\}\}\to1$ as
$m\to\infty$, then $\pi_n\to0$.
\end{theorem}

Setting $\beta=\alpha$ recovers the common-level convention.
A fixed $j$ satisfying \eqref{eq:iid-block-threshold} exists
because $\log(1/\alpha)>0$. The bound rules out a wrong-singleton
limit of one for either AIC-based rule whenever the UMCS
correct-singleton probability does not converge to zero.
With $j=1$, it gives same-sample dominance in correct-singleton
recovery; $j>1$ accommodates arbitrary fixed parameter counts
and thresholds through sample enlargement. No smoothness,
interior-parameter or positive-KL-gap assumptions are required.
See Supplementary Sections~\ref{proof_sufficient_conditions_for_umcs_better}
and~\ref{proof_impossible_separation} for proofs and, in the latter,
extensions to varying thresholds.

\section{Reducing the conservativeness of UMCS}
\subsection{A projection-based refinement of UMCS}
Universal inference can be conservative, particularly with
high-dimensional nuisance parameters~\citep{10.1093/biomet/asac064,10.1214/22-EJS2099,https://doi.org/10.1002/sta4.501}.
In UMCS, maximizing each candidate's evaluation likelihood
can lead to retaining many models. Following the quasi-reverse
information projection (qRIPR) construction
of~\citet{https://doi.org/10.1002/sta4.570}, we replace this
maximized likelihood by the likelihood at the projection of
the training-based reference distribution onto the candidate family.

The motivation for the qRIPR stems from the reverse information
projection (RIPR) of~\citet{10.5555/929461}. Under suitable conditions,
the RIPR $p_\star$ of a density $q$ onto a convex set
$\mathcal{P}$ of densities satisfies
\[
    E_p \left[ \dfrac{q(Y)}{p_\star(Y)} \right]
    \leq 1, \qquad p \in \mathcal{P}.
\]
\citet{hao2026general} compare
reverse-information-projection, conditional and
universal-inference constructions in exponential
families, including their expected logarithmic growth.
In applications, however, computing the RIPR may be difficult~\citep{ramdas2023gametheoretic,9244948,https://doi.org/10.1002/sta4.570}. The qRIPR provides
a computationally more tractable alternative by restricting
the projection to the parameterized family of interest.

Let $q_{\mathcal B}$ be the training-based reference density
defined in \eqref{eq:umcs-reference}. Assuming that the minimum
is attained, define
\[
  \widehat\lambda_{\mathcal B,\star}^{k}
  \in\operatorname*{argmin}_{\lambda\in\Lambda_k}
  D_{\mathrm{KL}}\left\{
    q_{\mathcal B},p_{\mathcal A}^{k}(\cdot;\lambda)
  \right\}.
\]
The qRIPR refinement uses
\[
  2\log T_n^{\mathrm{qRUMCS}}(k)
  =2\log q_{\mathcal B}(Y_{\mathcal A})
   -2\ell_{\mathcal A}^{k}
       (\widehat\lambda_{\mathcal B,\star}^{k}),
  \qquad k=1,\ldots,K,
\]
and the corresponding model confidence set is
\begin{equation*}
  \mathcal C_n^{\mathrm{qRUMCS}}(\alpha)
  =\left\{M_k\in\mathcal M:
       2\log T_n^{\mathrm{qRUMCS}}(k)
       \leq2\log(1/\alpha)\right\}.
\end{equation*}

The statistics satisfy
\begin{align}
    2\log T_n^{\mathrm{qRUMCS}}(k)
    &=
    2\log T_n^{\mathrm{UMCS}}(k)
    +
    2\left\{
        \ell_{\mathcal{A}}^k(\widehat{\lambda}_{\mathcal{A}}^k)
        -
        \ell_{\mathcal{A}}^k(\widehat{\lambda}_{\mathcal{B},\star}^k)
    \right\}.
    \label{eq:qrumcs-decomposition}
\end{align}
The second term in \eqref{eq:qrumcs-decomposition} is nonnegative
because $\widehat\lambda_{\mathcal A}^k$ maximizes the evaluation
likelihood. Thus, for the same split, reference and threshold,
\begin{equation*}
    \mathcal{C}_n^{\mathrm{qRUMCS}}(\alpha)
    \subseteq
    \mathcal{C}_n^{\mathrm{UMCS}}(\alpha).
\end{equation*}
The refinement therefore retains no more candidates.
However, parameter-space convexity does not imply convexity
of the density family, so RIPR $e$-validity need not extend
to qRIPR. Individual finite-sample coverage follows if,
for every $P\in M_k$,
\[
  E_P\left\{T_n^{\mathrm{qRUMCS}}(k)
       \,\middle|\, Y_{\mathcal B}\right\}\leq1
  \qquad P\text{-almost surely}.
\]
Taking expectations and applying Markov's inequality gives
$P\{M_k\in\mathcal C_n^{\mathrm{qRUMCS}}(\alpha)\}\geq1-\alpha$
for every $P\in M_k$.
These individual bounds do not imply the simultaneous guarantee
of Theorem~\ref{thm_umcs_coverage}. After studying $e$-validity,
we obtain simultaneous coverage by closed testing of suitable
intersection refinements in Section~\ref{subsec:closed-projection}.
\subsection{Exponential families, qRIPR and $e$-variables}
Consider a regular and minimal exponential family with natural
parameter space $\Theta\subseteq\mathbb R^p$ and
\[
\begin{aligned}
p(y;\theta)&=h(y)\exp\{\theta^\top T(y)-A(\theta)\},
\qquad\theta\in\Theta,\\
A(\theta)&=\log\int h(y)\exp\{\theta^\top T(y)\}\,dy.
\end{aligned}
\]
Here $h$ is the carrier function, $T(y)$ the sufficient statistic,
and $A$ the log-partition function, extended to $+\infty$
where the integral diverges.

Let \(\Theta_0\subseteq\Theta\) be a nonempty closed convex set, and let \(\widehat\theta_{\mathcal{B}}\in\Theta\) be a training-based parameter estimate. Conditional on the training observations $Y_{\mathcal B}$, we treat \(\widehat\theta_{\mathcal{B}}\) as fixed. The KL divergence satisfies
\begin{equation*}
D_{\mathrm{KL}}\left\{
    p(\cdot;\widehat\theta_{\mathcal B}),
    p(\cdot;\theta)
\right\}
=A(\theta)-A(\widehat\theta_{\mathcal B})
-(\theta-\widehat\theta_{\mathcal B})^\top
 \nabla A(\widehat\theta_{\mathcal B})
=:B_A(\theta:\widehat\theta_{\mathcal B}),
\end{equation*}
where \(B_A\) is the Bregman divergence~\citep{BREGMAN1967200} associated with \(A\). Assuming that the minimum is attained, the qRIPR parameter is therefore
\begin{equation*}
\widehat\theta_{\mathcal{B},\star}
=
\arg\min_{\theta\in\Theta_0}
B_A(\theta:\widehat\theta_{\mathcal{B}}).
\end{equation*}
For any \(\theta_0\in\Theta_0\), direct calculation yields
$$
E_{\theta_0}
\left[
\dfrac{p(Y;\widehat\theta_{\mathcal{B}})}
{p(Y;\widehat\theta_{\mathcal{B},\star})}
\right] =
\exp\left\{
A(\widehat\theta_{\mathcal{B}}+\theta_0-\widehat\theta_{\mathcal B,\star})
-A(\widehat\theta_{\mathcal{B}})
-A(\theta_0)
+A(\widehat\theta_{\mathcal{B},\star})
\right\}.
$$
Consequently, the qRIPR likelihood ratio is an $e$-variable if and only if
\begin{equation}\label{valid_e_value_exp}
A(\widehat\theta_{\mathcal{B}}+\theta_0-\widehat\theta_{\mathcal{B},\star})
-A(\widehat\theta_{\mathcal{B}})
-A(\theta_0)+A(\widehat\theta_{\mathcal B,\star})
\le0,
\qquad \theta_0\in\Theta_0.
\end{equation}
For one-parameter exponential families, convexity of the null
parameter set $\Theta_0 \subseteq \Theta \subseteq \mathbb{R}$
is sufficient for~\eqref{valid_e_value_exp} to hold,
as follows from \citet[Section~4.4]{KOOLEN202269}.
The conclusion does not, however, generally extend to
exponential families with multidimensional natural parameters,
as the following example demonstrates.
\begin{example}\label{counter_e_variable}
In the Gaussian family $N(\mu,\sigma^2)$, $\mu\in\mathbb R$,
$\sigma^2>0$, take reference $N(0,2)$ and null family
$\mathcal P_0=\{N(\mu,1):\mu\in\mathbb R\}$.
The within-family KL projection is $N(0,1)$, but
$$
E_{N(1,1)}
\left[
\varphi(Y;0,2)/\varphi(Y;0,1)
\right]
=
\frac{1}{\sqrt2}
E_{N(1,1)}[\exp(Y^2/4)]
=e^{1/2}>1,
$$
where \(\varphi(y;\mu,\sigma^2)\) denotes the Gaussian density. Thus, the qRIPR likelihood ratio is not an $e$-variable for \(\mathcal P_0\).
Note that the null parameter set is convex under both the conventional and natural parameterizations of the Gaussian family.
\end{example}
The qRIPR likelihood ratio need not be an $e$-variable even for independent Bernoulli, binomial or Poisson observations under compact convex constraints on their joint natural parameter; see Section~\ref{discrete_counters} of the supplement for counterexamples.

\subsection{Gaussian validity under convex parameter constraints}
\label{subsec:gaussian-qripr}

We now give a sufficient condition for Gaussian families with
convex constraints on the mean vector and a scalar multiplier
of a known covariance matrix. It recovers fixed-covariance
and regression cases and covers certain constrained projections
with a smaller variance multiplier.

For a symmetric positive-definite matrix $S$, write
$\langle u,z\rangle_{S^{-1}}=u^\top S^{-1}z$ and
$\|u\|_{S^{-1}}^2=u^\top S^{-1}u$.

\begin{theorem}[A sufficient condition for Gaussian qRIPR validity]
\label{thm:gaussian-qripr}
Let $d\ge1$, let $S\in\mathbb R^{d\times d}$ be fixed and symmetric
positive definite, and fix $Q=N_d(a,sS)$, where $a\in\mathbb R^d$ and
$s>0$. Let $\mathcal P_C=\{P_{m,v}=N_d(m,vS):(m,v)\in C\}$,
where $C\subseteq\mathbb R^d\times(0,\infty)$ is nonempty and convex.
Assume that the within-family KL projection is attained at
\[
 (b,t)\in\underset{(m,v)\in C}{\operatorname{argmin}}\,
 D_{\mathrm{KL}}(Q,P_{m,v}),
 \qquad P_\star=P_{b,t}.
\]
For $(m,v)\in C$, define
\begin{equation*}
 \Gamma(m,v)
 =
 2t\langle b-a,m-b\rangle_{S^{-1}}
 +
 \{d(t-s)-\|b-a\|_{S^{-1}}^2\}(v-t).
\end{equation*}
If
\begin{equation}
 \Gamma(m,v)\ge (s-t)_+\|m-b\|_{S^{-1}}^2,
 \qquad (m,v)\in C,
 \label{eq:gaussian-quadratic-margin}
\end{equation}
where $x_+=\max\{x,0\}$, then $T=q/p_\star$ is an $e$-variable for
$\mathcal P_C$ and $\sup_{(m,v)\in C}E_{P_{m,v}}\{T(Y)\}=1$.
Here $q$ and $p_\star$ are the densities of $Q$ and $P_\star$,
respectively. If $t\ge s$, condition
\eqref{eq:gaussian-quadratic-margin} holds automatically.
\end{theorem}
We refer to \eqref{eq:gaussian-quadratic-margin}
as the quadratic-margin condition.
For $t<s$, it strengthens the first-order projection
inequality $\Gamma(m,v)\ge0$ by requiring a quadratic
margin in the mean displacement $m-b$.
A proof is given in Section~\ref{sec:proof-gaussian-qripr} of the supplement.
For $d=1$ and $S=1$, the theorem includes the variance-ordering condition
$t\ge s$ as a special case. The known-covariance Gaussian mean result is
obtained by taking $S=\Sigma$, $s=t=1$, and
$C=C_\mu\times\{1\}$, where $C_\mu$ is a nonempty closed convex set
of mean vectors.
This includes the coordinate-restricted Gaussian mean
setting discussed by
\citet[Section~4.1.1]{grunwald_et_al_simple}.

For an independent training--evaluation split, apply the theorem
conditionally to the training-based reference and projection.
If its assumptions hold almost surely under every distribution
in the candidate family, taking expectations establishes
individual $e$-validity.
\begin{example}[A smaller projected variance]
\label{ex:gaussian-smaller-variance}
Let $Q=N(-1,2)$ and $C=[0,2]\times[1/2,1]$. Over this rectangle,
the Gaussian KL objective is strictly increasing in $m$ and strictly decreasing in $v$,
so its unique minimizer is $(b,t)=(0,1)$. In particular, $t<s$.
Nevertheless,
\[
 \Gamma(m,v)-(s-t)(m-b)^2
 =m(2-m)+2(1-v)\ge0,
 \qquad (m,v)\in C.
\]
Theorem~\ref{thm:gaussian-qripr} therefore establishes $e$-validity
throughout this two-parameter null family.
\end{example}
Condition~\eqref{eq:gaussian-quadratic-margin} is sufficient
but not necessary. Supplementary
Section~\ref{sec:gaussian-geometry} gives an exact vertex
criterion for compact polytopal parameter sets when
$t<s$, together with an extreme-point necessary condition.

One may also use qRUMCS whenever the training data certify
conditional $e$-validity, for example through the quadratic-margin
condition or vertex criterion, and use baseline UMCS as a fallback.
This training-measurable choice preserves conditional expectation
at most one under every distribution in the candidate family.
It therefore preserves individual finite-sample coverage and
containment in baseline UMCS, but does not automatically give
simultaneous coverage.

A projection construction for Gaussian regression with
unknown variance is studied by
\citet[Section~4.4]{grunwald_et_al_simple}.
In Section~\ref{normal_linear_model_example}, the projected
variance equals the reference variance plus a nonnegative
residual-mean term. Thus $t\ge s$, and
Theorem~\ref{thm:gaussian-qripr} gives $e$-validity conditional
on the training data and design. The simulations assess
the resulting reduction in retained models.

\subsection{Simultaneous coverage by closed testing}
\label{subsec:closed-projection}

To obtain simultaneous coverage, we use closed testing
\citep{marcus1976closed}, with its $e$-value formulation
\citep[Section~5]{vovk2021evalues}; see also
\citet{ArnoldEtAl2026SequentialMCS} for related use of closed testing for sequential model
confidence sets. We construct the local intersection tests
to preserve containment in baseline UMCS.

Write $[K]=\{1,\ldots,K\}$ and, for each nonempty index set
$I\subseteq[K]$, define the intersection family
$M_I=\bigcap_{i\in I}M_i$.
Work under the independent-split setup of
Section~\ref{section_umcs_main}, conditionally on any design
variables. Let $\mathcal F_{\mathcal B}$ be the sigma-field
generated by the training observations and that design.
For nonempty $M_I$, choose a nonnegative local statistic $E_I$
such that, for every $P\in M_I$,
\[
 E_P(E_I\mid\mathcal F_{\mathcal B})\le1
 \quad\text{almost surely},
 \qquad
 E_I\ge\max_{k\in I}T_n^{\mathrm{UMCS}}(k).
\]
Set $E_I=+\infty$ if $M_I=\varnothing$. Otherwise, let
$\mathcal P_{\mathcal A,I}=\{p_{\mathcal A,P}:P\in M_I\}$,
where $p_{\mathcal A,P}$ is the evaluation density under $P$.
Assuming attainment, choose an $\mathcal F_{\mathcal B}$-measurable
KL minimizer and its ratio:
\[
p_{\mathcal B,\star}^I
\in\operatorname*{argmin}_{p\in\mathcal P_{\mathcal A,I}}
D_{\mathrm{KL}}(q_{\mathcal B},p),
\qquad
E_I=\dfrac{q_{\mathcal B}(Y_{\mathcal A})}
{p_{\mathcal B,\star}^I(Y_{\mathcal A})}.
\]
The second condition follows from $M_I\subseteq M_k$ for
$k\in I$; conditional $e$-validity must be established separately.
The common UMCS likelihood bound makes
$E_I=\max_{k\in I}T_n^{\mathrm{UMCS}}(k)$ a valid fallback
satisfying both conditions. An $\mathcal F_{\mathcal B}$-measurable
choice between this fallback and a conditionally valid projection
preserves validity, allowing selective projection across
intersections while preserving simultaneous coverage and
containment in baseline UMCS.

\begin{proposition}[A closed projection refinement]
\label{prop:closed-projection}
Assume that the above statistics are measurable and well defined.
Define
\[
 R_n(k)=\min_{I\subseteq[K]:\,k\in I}E_I,
 \qquad
 \mathcal C_n^{\mathrm{ref}}(\alpha)
 =\{M_k\in\mathcal M:R_n(k)\le1/\alpha\}.
\]
Then, for every $\alpha\in(0,1)$ and true distribution $P$,
\[
 P\{\mathcal M_0\subseteq
       \mathcal C_n^{\mathrm{ref}}(\alpha)
       \mid\mathcal F_{\mathcal B}\}\ge1-\alpha
 \quad\text{almost surely}.
\]
Moreover, putting
$\mathcal C_n^{\mathrm{loc}}(\alpha)
=\{M_k:E_{\{k\}}\le1/\alpha\}$, we have
\[
 \mathcal C_n^{\mathrm{loc}}(\alpha)
 \subseteq\mathcal C_n^{\mathrm{ref}}(\alpha)
 \subseteq\mathcal C_n^{\mathrm{UMCS}}(\alpha).
\]
If the singleton tests are the valid qRUMCS statistics, then
$\mathcal C_n^{\mathrm{loc}}=\mathcal C_n^{\mathrm{qRUMCS}}$.
No nesting assumption is required.
\end{proposition}

A proof is given in Supplementary
Section~\ref{sec:closed-projection-proof}.
The refined set retains no more misspecified candidates than
baseline UMCS on any dataset, so it inherits the exclusion
conclusion of Theorem~\ref{thm_wrong_models} under its assumptions.
Together with simultaneous coverage, this gives the
set-consistency conclusion of
Corollary~\ref{cor_confidence_set_consistency} for deterministic
$\alpha_n\to0$ with $\log(1/\alpha_n)=o(n)$.

In the product-Bernoulli example of Supplementary
Section~\ref{sec:closed-projection-example}, using reference
rule \eqref{eq:umcs-reference}, individual qRUMCS coverage
exceeds $95\%$ for every correct candidate, but simultaneous
coverage is $961/1024<0.95$. Closure raises it to $1013/1024$.
The example also shows that neither containment in
Proposition~\ref{prop:closed-projection} can generally be replaced by equality.

\section{Simulation studies}
\subsection{Gaussian linear regression}
\label{normal_linear_model_example}
We compare baseline UMCS, its penalized variant (UMCS-pen),
its individual qRIPR refinement (qRUMCS), and the closed
refinement of Section~\ref{subsec:closed-projection}
(Closed qRUMCS) in a Gaussian regression setting
similar to that of \citet{lithesis}.
All candidate models specify the conditional distribution of
the responses given the full covariate design. Let
$Z_i=(X_{i,1},X_{i,2},X_{i,2}^2)^\top$. The seven candidates are
\[
 M_k:\quad Y_i=\beta_0+\sum_{j\in J_k}\beta_jZ_{i,j}+\varepsilon_i,
 \qquad \varepsilon_i\stackrel{\mathrm{iid}}{\sim}N(0,\sigma^2),
\]
where every model includes an intercept and an unknown variance, and
\[
 (J_1,\ldots,J_7)
 =(\{1\},\{2\},\{3\},\{1,2\},\{1,3\},\{2,3\},\{1,2,3\}).
\]
We generate mutually independent covariates and errors with
$X_{i,1}\sim\mathrm{Bernoulli}(1/2)$, $X_{i,2}\sim N(0,1)$
and $\varepsilon_i\sim N(0,1/2)$, independently across subjects,
and set $Y_i=1+X_{i,1}+X_{i,2}+\varepsilon_i$.
Thus $\mathcal M_0=\{M_4,M_7\}$, with $M_4$ the smallest correct family.

Condition on the training sample and the design, and write the
reference distribution as $Q_{\mathcal B}=N_r(a_{\mathcal B},s_{\mathcal B}I_r)$,
where $r=|\mathcal A|$, $a_{\mathcal B}$ is the training-based
reference mean evaluated at the evaluation covariates, and
$s_{\mathcal B}>0$ is the fitted variance. Let $X_{\mathcal A,k}$ be the evaluation
design matrix of $M_k$, including its intercept, and let
$H_k=X_{\mathcal A,k}X_{\mathcal A,k}^{+}$ be the orthogonal
projector onto the candidate mean space, where $+$ denotes
the Moore--Penrose inverse. The within-family KL projection
is $N_r(b_k,t_kI_r)$, with
\begin{equation}
 b_k=H_ka_{\mathcal B},\qquad
 t_k=s_{\mathcal B}
   +\dfrac{\|(I_r-H_k)a_{\mathcal B}\|^2}{r}.
 \label{qripr_linear_model_values}
\end{equation}
Since $t_k\ge s_{\mathcal B}$,
Theorem~\ref{thm:gaussian-qripr} establishes conditional
$e$-validity. A derivation is given in Supplementary
Section~\ref{appendix_derivation_qripr_normal_linear_model}.
Under full column rank of the encompassing evaluation design,
the distinct intersection families are the seven candidates
and the intercept-only Gaussian family with unknown variance.
Thus the closed refinement requires one additional projection
and minima over predictor subsets; see Supplementary
Section~\ref{sec:closed-projection-regression}.
Baseline UMCS respects model inclusion because maximized
evaluation likelihoods are monotone under inclusion.
The individual projection refinement need not preserve
this property. The closed refinement restores it whenever
the local statistics depend only on their intersection
families.

We use the same $10^5$ accepted datasets and equal splits
for all four procedures at each $n\in\{30,50,100,200\}$,
with $\gamma=1/2$ and $\alpha=0.05$.
Supplementary Section~\ref{sec:linear-simulation-implementation}
describes the fitting checks and accepted sampling distribution.
UMCS-pen uses \eqref{penalized_umcs} with $p_k=|J_k|+2$,
counting the intercept, selected regression coefficients and
unknown variance. Table~\ref{tab:gaussian-summary} reports
simultaneous coverage and mean false-model retention.
Since $M_7$ is always retained here, simultaneous coverage
of $\mathcal M_0$ equals inclusion of $M_4$.

\begin{table}[t]
\centering
\small
\setlength{\tabcolsep}{3.5pt}
\begin{tabular}{rrrrrrrrr}
\toprule
& \multicolumn{4}{c}{Simultaneous coverage (\%)}
& \multicolumn{4}{c}{Mean false models retained} \\
\cmidrule(lr){2-5}\cmidrule(lr){6-9}
$n$ & UMCS & Pen. & qR & Closed & UMCS & Pen. & qR & Closed \\
\midrule
30 & 99.995 & 99.841 & 99.937 & 99.949 & 3.685 & 3.148 & 3.035 & 3.163 \\
50 & 99.993 & 99.802 & 99.903 & 99.916 & 2.223 & 1.727 & 1.441 & 1.554 \\
100 & 99.996 & 99.800 & 99.915 & 99.918 & 0.677 & 0.461 & 0.286 & 0.321 \\
200 & 99.998 & 99.789 & 99.904 & 99.906 & 0.078 & 0.049 & 0.023 & 0.026 \\
\bottomrule
\end{tabular}
\caption{Simultaneous coverage of $M_4$ and $M_7$ and mean number
of misspecified candidates retained over $10^5$ accepted datasets
per sample size, with $\alpha=0.05$, $\gamma=1/2$ and error variance
$1/2$. Pen., qR and Closed denote UMCS-pen, qRUMCS and Closed
qRUMCS, respectively. Every procedure retained $M_7$ in every replicate.}
\label{tab:gaussian-summary}
\end{table}

Closure preserves most of the reduction in false-model retention
achieved by the individual projection statistics. At $n=100$,
the mean decreases from $0.677$ for UMCS to $0.286$ for qRUMCS,
and is $0.321$ after closure. Across the sample sizes considered,
the closed refinement preserves approximately $80\%$--$93\%$
of the reduction from UMCS to qRUMCS. All four procedures remain
conservative relative to the nominal $95\%$ simultaneous coverage
level in this experiment. Detailed retention frequencies,
statistic distributions and paired comparisons are given in
Supplementary Section~\ref{sec:linear-simulation-details}.

\subsection{Comparison with existing methods}
\label{subsec:comparison-existing}

We compare UMCS, qRUMCS and Closed qRUMCS with the cumulative
Akaike-weight (CAW), ordinal AIC and evidence-ratio (ER)
procedures of \citet{book2004}, the model confidence set
procedure (MCS) of \citet{https://doi.org/10.3982/ECTA5771},
make-a-cut (MAC) of \citet{liulijiang}, and the $F$-test-based
variable-selection confidence set (F-VSCS) of
\citet{9d64ee27-57e3-3f61-9bf4-fc3e0e317bd6}.
We retain the regression mean, covariate distributions and
seven candidates of Section~\ref{normal_linear_model_example},
with $n\in\{30,50,100,200,250,300\}$ and
$\sigma_\varepsilon^2\in\{0.5,1,2\}$.

Each configuration uses the same $10^5$ accepted datasets
across procedures. UMCS, qRUMCS and Closed qRUMCS use the
same equal split and $\alpha=0.05$; the other procedures use
the full dataset. Supplementary Section~\ref{sec:comparison-details}
specifies the confidence-set rules, fitting conventions and
accepted sampling distribution.

We report $M_4$ inclusion and mean set size as common
descriptive measures for procedures with different inferential
targets. Since $M_7$ is also correct, smaller sets need not
represent greater exclusion of misspecified models.
Supplementary Section~\ref{sec:simultaneous-comparison}
reports simultaneous inclusion and false-model retention for
six procedures at $n=30$ and $\sigma_\varepsilon^2=2$.

Figure~\ref{fig:comparison-main} shows variance $1$; all three
variances appear in Supplementary
Figure~\ref{fig:comparison-all-noise}. At $n=100$, mean set
sizes are $3.611$, $2.831$ and $2.932$ for UMCS, qRUMCS and
Closed qRUMCS, with $M_4$ inclusion frequencies of
$99.996\%$, $99.890\%$ and $99.898\%$, respectively.
Across configurations, closure preserves approximately
$70\%$--$96\%$ of the projection-induced reduction in mean
false-model retention. F-VSCS has mean size $1.957$ and
$M_4$ inclusion $94.979\%$ at this configuration.
Thus closure preserves much of the projection benefit, although
substantial conservativeness remains relative to the
specialized full-sample Gaussian benchmark.

\begin{figure}[t]
\centering
\includegraphics[width=\textwidth]{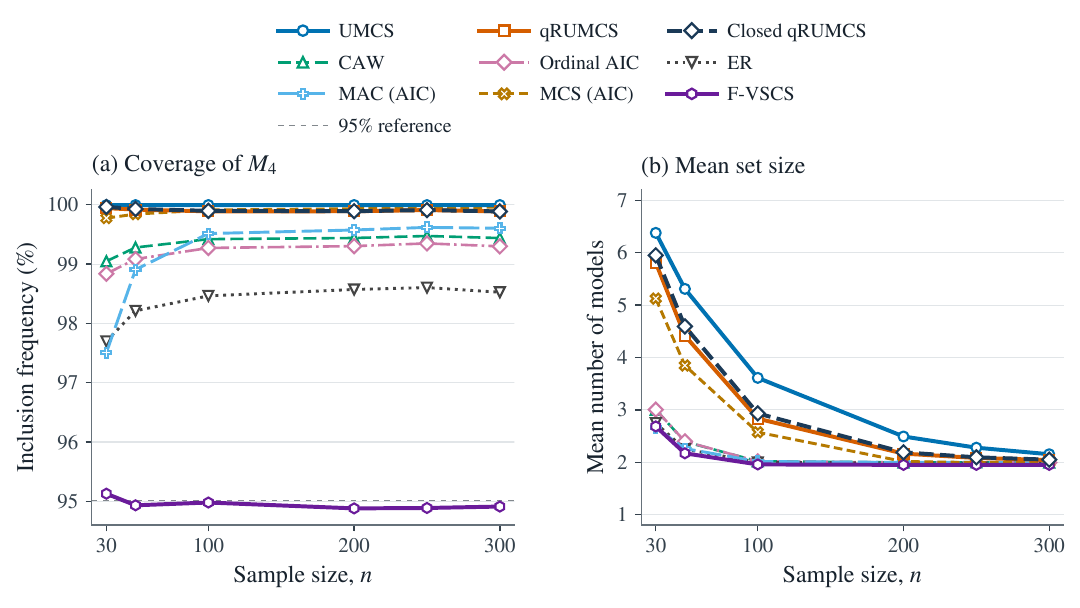}
\caption{Empirical inclusion frequency of $M_4$ (left) and
mean number of retained models (right) at error variance
$\sigma_\varepsilon^2=1$. Each point summarizes $10^5$
accepted datasets; the horizontal reference line marks $95\%$.
The three UMCS procedures use the same equal split; the remaining
methods use the full sample. MAC and MCS use their AIC-based
implementations. See Supplementary Section~\ref{sec:comparison-details}.}
\label{fig:comparison-main}
\label{fig5}
\end{figure}

\section{A survival example with limited follow-up}
We next examine how boundary behaviour and limited follow-up
affect discrimination between correctly specified and
misspecified model families.
For $n=2N$ independent subjects, let $T_i$ and $\tau_i$
denote the adverse-event and administrative censoring times.
We observe
\[
Y_i=\min(T_i,\tau_i),\qquad
\delta_i=\mathds{1}(T_i\leq\tau_i).
\]
With hazard $h$, the survival function is
$S(t)=\exp\left\{-\int_0^t h(u)\D{u}\right\}$;
a censored observation ($\delta_i=0$) contributes
$S(\tau_i)$ to the likelihood.

Let $M_1$ be the model with hazard
$$
h_1(t; \lambda) = 
    \begin{cases}
        \lambda_j, &  a_{j-1} < t \leq a_j, \quad j=1,\ldots,11,\\
        \lambda_{12}, & t > b,
    \end{cases}
$$
where
$0 = a_0 < a_1 < \dots < a_{11} = b = 7/4$, $\lambda_j \geq 0$, $j = 1, \ldots, 11$, and $\lambda_{12} > 0$.
This piecewise-exponential model has 12 unknown hazards.
Initially, let $\lambda_{0,1}=\cdots=\lambda_{0,11}=0$ and
$\lambda_{0,12}>0$: no event occurs by $b$, but an event
occurs eventually with probability one.
The censoring design below leaves $\lambda_{12}$
unidentifiable, so we exclude it from AIC and use $p_1=11$.
The misspecified competitor is
$M_2:T_i\sim\mathrm{Exp}(\theta)$, with
$\theta\in[\theta_L,\theta_U]$ and $0<\theta_L<\theta_U$;
thus $p_2=1$.
Suppose subjects are enrolled in pairs, with administrative censoring times
\begin{equation}\label{censoring_geometric}
\tau_{2r - 1} = \tau_{2r} = \dfrac{7}{2} 2^{-r}, \quad r = 1, 2, \ldots .
\end{equation}
A latency period before adverse events motivates a model
permitting zero early hazard, whereas the competing exponential
family has hazard bounded away from zero.
The geometric schedule is a stylized design with increasing
subject numbers but bounded total administrative follow-up,
$\sum_{i=1}^{2N}\tau_i=7(1-2^{-N})$.

At $\lambda_{0,1}=\cdots=\lambda_{0,11}=0$, all subjects
are censored almost surely. The full log likelihood under $M_1$ is
\[
\ell_{2N}^1(\lambda)
=\sum_{i=1}^{2N}\log S(\tau_i;\lambda)
=-\sum_{j=1}^{11}\lambda_jE_{2N}(j),
\]
where $E_{2N}(j)>0$ is the total observed person-time in
interval $j$. Thus $\widehat\lambda_j=0$, $j=1,\ldots,11$,
and $\widehat\ell_{2N}^1=0$.
The likelihood is constant in $\lambda_{12}$, so any positive
value maximizes it.
Under $M_2$, $\ell_{2N}^2(\theta)=-7\theta(1-2^{-N})$
is strictly decreasing, giving
$\widehat\ell_{2N}^2=-7\theta_L(1-2^{-N})$.
Set $\theta_L=1$ and fix $\theta_U>1$.
Split the observations into odd and even indices, giving
independent evaluation and training subsamples
$\mathcal A$ and $\mathcal B$, respectively, each of size $N$.
In the notation of
Proposition~\ref{sufficient_conditions_for_umcs_better},
the preceding likelihood calculations give
\[
 G_{2N}=7(1-2^{-N}),\qquad
 B_{2N}=W_{2N}=\dfrac72(1-2^{-N}),\qquad
 d=p_1-p_2=10.
\]
Indeed, the fitted early hazards under $M_1$ are zero in
both subsamples, and each half contributes administrative
follow-up $(7/2)(1-2^{-N})$.
For $\alpha=0.05$ and $c=2$, we have, for every $N\ge1$,
\[
 B_{2N}>0,\qquad
 d-G_{2N}=3+7\,2^{-N}>\max\{1,\log19\},
\]
whereas $W_{2N}>\log20$ if and only if $N\ge3$.
Proposition~\ref{sufficient_conditions_for_umcs_better}
therefore gives
\[
 \mathcal C_{2N}^{\mathrm{UMCS}}(0.05)=\{M_1\},
 \qquad
 \mathcal C_{2N}^{\mathrm{ordinal}}(2)
 =\mathcal C_{2N}^{\mathrm{CAW}}(0.05)=\{M_2\},
 \qquad N\ge3,
\]
almost surely. For $N=1,2$, $M_1$ is still the reference,
but $\log T_{2N}^{\mathrm{UMCS}}(2)=W_{2N}\le\log20$,
so UMCS retains both candidates; the two AIC-based rules
already retain only $M_2$.
The subject-specific censoring times make the observed-data
distributions non-identical, placing this example outside
the i.i.d. likelihood setting of Theorem~\ref{impossible_separation}.

We next examine how the comparison changes as the true
early hazard increases from zero and as administrative
follow-up grows with sample size.
We use equally spaced cutpoints \(a_j=jb/11\) and fit the eleven early hazards separately. In each fitted sample, \(\widehat\lambda_j=D_j/E_j\) when \(E_j>0\), with the maximizing value zero selected when \(D_j=E_j=0\). The exponential rate is estimated by \(\widehat\theta=\min\{2,\max\{1,D/\sum_iY_i\}\}\), where $D$ is the total number of observed events,
$\sum_i Y_i$ is the total observed person-time,
and $D_j$ and $E_j$ are the observed event count
and observed person-time in interval $j$, respectively.
For $M_2$, we set $\theta_U = 2$ and retain $\theta_L = 1$.

First, we set
$\lambda_{0,1}=\cdots=\lambda_{0,11}=\eta$
and vary $\eta$ while retaining the geometric censoring
design.
Table~\ref{near_boundary_simulation} reports empirical
exact-recovery percentages, corresponding to
$\mathcal C_n=\{M_1\}$, for $n=200$ and
$\eta\in\{0,0.005,0.01,0.05,0.1\}$.
\begin{table}
\centering
\begin{tabular}{rrrr}
\toprule
$\eta$ & UMCS & Ordinal AIC & 95\% CAW \\
\midrule
0 & 100.00 & 0.00 & 0.00 \\
0.005 & 96.76 & 0.00 & 0.00 \\
0.01 & 92.80 & 0.00 & 0.00 \\
0.05 & 71.12 & 0.04 & 0.02 \\
0.1 & 49.58 & 0.02 & 0.00 \\
\bottomrule
\end{tabular}
\caption{Empirical exact recovery percentages for $n=2N=200$ and 5000 replicates under geometric censoring. Exact recovery means $\mathcal C_n=\{M_1\}$. The exponential rate is fitted over $[1,2]$, with AIC counts $p_1=11$ and $p_2=1$, excluding the unidentifiable tail hazard from $p_1$. UMCS uses $\alpha=0.05$; the ordinal cutoff is $c=2$ and the cumulative-weight target is $0.95$.}
\label{near_boundary_simulation}
\end{table}
Positive values of \(\eta\) move the early hazard parameters into the interior, while preserving the bounded amount of administrative follow-up under the geometric design.
Under this design, the expected total number of observed
failures satisfies
\[
E_\eta(D)
= \sum_{i=1}^{2N}\{1-\exp(-\eta\tau_i)\}
\leq 7\eta(1-2^{-N}).
\]
Even at the largest $\eta$ in
Table~\ref{near_boundary_simulation}, the expected number
of observed failures is less than one: interior early hazards do not
remove the scarcity of observed event information.

Proposition~\ref{sufficient_conditions_for_umcs_better}
also yields a finite-sample lower bound on the probability
of opposing singleton sets when $0<\eta<1$, for which
$M_2$ remains misspecified.
Write $P_\eta$ for the law of the observed data under these
early hazards. On $\{D=0\}$, every observation is
$(\tau_i,0)$, so all fitted likelihoods coincide with those
in the zero-hazard calculation. This event therefore satisfies
the three conditions of
Proposition~\ref{sufficient_conditions_for_umcs_better}
simultaneously when $N\ge3$. By independence of the subjects,
\begin{equation}
 P_\eta(\mathcal O_{2N})
 \ge P_\eta(D=0)
 =\exp\{-7\eta(1-2^{-N})\}
 \ge e^{-7\eta},\qquad N\ge3,
 \label{eq:survival-opposition-lower-bound}
\end{equation}
where $\mathcal O_{2N}$ is the opposing-singleton event
with $\alpha_{2N}=0.05$ and $c_{2N}=2$.
Thus the probability that UMCS returns $\{M_1\}$ while
both AIC-based rules return $\{M_2\}$ remains bounded
away from zero as the number of subjects grows.
The uniform lower bound $e^{-7\eta}$ also applies to
UMCS exact recovery and equals approximately $0.7047$
at $\eta=0.05$ and $0.4966$ at $\eta=0.1$.
It quantifies how bounded follow-up can preserve
the zero-failure fitting pattern even when the true early
hazards are positive.

UMCS has substantially better exact recovery, although its
recovery probability decreases as $\eta$ increases.
Since $M_2\subseteq M_1$, the maximized evaluation likelihood
under $M_1$ dominates either training reference likelihood. Thus
$T_n^{\mathrm{UMCS}}(1)\leq1$ and $M_1$ is always retained:
the decline reflects more frequent retention of both candidates.
Across Table~\ref{near_boundary_simulation}, ordinal AIC
returns the incorrect singleton $\{M_2\}$ in at least
$99.86\%$ of replicates, and $95\%$ CAW in at least $95.48\%$.

\begin{figure}
    \centering
    \includegraphics[width=0.75\textwidth]{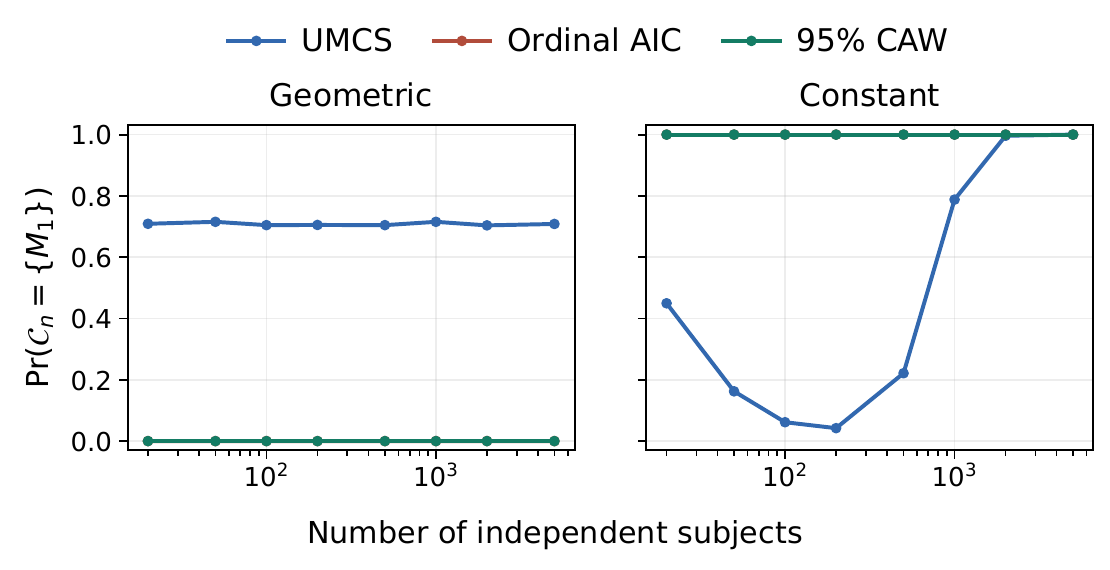}
    \caption{
    Empirical exact recovery probabilities
    $\widehat{P}(\mathcal{C}_n=\{M_1\})$
    for geometric and constant administrative censoring designs,
     based on $5000$ replicates
    with $\eta = 0.05$, and sample sizes ranging from $20$ to $5000$.
    The AIC parameter counts are $p_1=11$ and $p_2=1$.
    The ordinal AIC and CAW curves largely overlap.
    }
    \label{different_admin_times}
\end{figure}

We then fix $\eta=0.05$ and compare the geometric
design \eqref{censoring_geometric} with the constant
design $\tau_{2r-1}=\tau_{2r}=b$, $r=1,2,\ldots$.
Figure~\ref{different_admin_times} reports empirical
exact-recovery probabilities as a function of sample
size under the two designs.
The total administrative follow-up is bounded under
the geometric design and grows linearly with sample
size under the constant design.

Under the geometric design, UMCS outperforms the
AIC-based methods in terms of exact recovery.
Under the constant design, the AIC-based methods
perform well, whereas UMCS exhibits an initial decline
in exact recovery before eventually approaching their
performance.

Even when $\eta>0$, an early interval without training
failures has $\widehat\lambda_{\mathcal B,j}=0$.
If $M_1$ supplies the reference and $\mathcal A$ contains
a failure in that interval, then
$\ell_{\mathcal A}^1(\widehat\lambda_{\mathcal B})=-\infty$
and both models are retained.

Under the geometric design, the event of no training failures
and at least one evaluation failure has probability bounded
away from zero. It follows that UMCS exact-recovery probability
is bounded away from one for every fixed $0<\eta<1$;
Supplementary Section~\ref{sec:survival-recovery-bounds}
gives a complementary upper bound and its derivation.

Under constant censoring, evaluation failures initially
become more common while some intervals still have no training failures.
As sample size grows, training failures accumulate throughout the early
intervals: for fixed $\eta>0$, the probability of any zero
training-hazard estimate tends to zero, reducing zero
reference likelihoods.

The initial decline depends on the reference fit.
Strictly positive training-based hazard estimates would
prevent these zero reference likelihoods while preserving
simultaneous finite-sample coverage, although their effect
on exact recovery need not be uniformly beneficial.

These experiments illustrate the interaction of boundary
behaviour, fixed complexity penalties and follow-up design.
At zero early hazard, the fit is on the boundary, while bounded
follow-up prevents likelihood evidence from overcoming the fixed
AIC penalty. With positive hazards, sparse failures can still yield
zero training estimates and conservative UMCS sets; accumulating
information in every early interval reduces this effect.
Under geometric censoring, increasing subject numbers alone
need not resolve disagreement.
How follow-up growth and allocation affect relative finite-sample
performance remains a question for further work.

\section{Conclusion}

UMCS provides simultaneous finite-sample coverage of all
correctly specified candidate families under an independent
training--evaluation split, without the usual likelihood
regularity assumptions. Our correct-model limits use regularity
and nesting; weaker likelihood conditions give exclusion and,
with a vanishing significance level, set consistency.
The AIC comparisons illustrate how boundary behaviour, combined with bounded likelihood separation, can sustain disagreement between procedures with different inferential targets.

The AIC-like adjustment gives model-specific asymptotic coverage
bounds in the regular nested setup. Under conditional $e$-validity,
qRUMCS gives individual-model coverage, with explicit Gaussian
sufficient conditions; exponential-family counterexamples show
that parameter-space convexity alone is insufficient.
Closed testing of suitable intersection refinements gives
simultaneous coverage within baseline UMCS and preserves most
of the projection improvement in Gaussian regression simulations. The survival study shows how boundary
behaviour and follow-up allocation govern discrimination.
Although conservativeness remains relative to the specialized
$F$-testing benchmark in regular linear models, UMCS provides
simultaneous finite-sample coverage even in irregular and nonnested
settings under independent splitting.

Further work could address simultaneous exclusion and set
consistency for growing candidate collections, extend qRIPR
validity beyond Gaussian families, and define confidence sets for
best-approximating families when every candidate is misspecified,
building on inference for projection distributions
\citep{10.1093/biomet/asaf070}.

\section*{Statement on AI use}
During the preparation of this work, the author used
ChatGPT (OpenAI; GPT-6 Astra Pro) to assist with the formulation
and refinement of mathematical examples, arguments and proofs;
literature searches and reference checking; development,
debugging and execution of simulation code; preparation and
interpretation of numerical summaries, tables and figures; and
organization, drafting and revision of the manuscript.
The author takes full responsibility for the content of the
publication, including the mathematical arguments, numerical
results, interpretations and citations.

\section*{Acknowledgement}
I am grateful to Anthony Davison for his help in preparing this paper and to Nancy Reid for her support and encouragement. Most of the research was carried out during my doctoral studies at the \'Ecole polytechnique f\'ed\'erale de Lausanne (EPFL). This work was financially supported by the Swiss National Science Foundation and the Natural Sciences and Engineering Research Council of Canada.

\section*{Supplementary material}
The supplementary material contains proofs, additional geometric
results for Gaussian projections, and details and further results
for the simulation studies.

\bibliographystyle{biometrika}
\bibliography{bibliography}

\clearpage
\section*{Supplementary material for ``Model confidence sets via universal inference''}
\label{SM}
This supplement provides proofs and regularity conditions for
the main results, additional results and counterexamples for
quasi-reverse information projection (qRIPR) likelihood ratios,
and further details and results for the simulation studies.
Notation and definitions follow the main paper unless
otherwise stated.

\appendix
\counterwithin{equation}{section}
\section{Proof of Theorem~\ref{thm_umcs_coverage}}
\label{proof_thm_umcs_coverage}

Write $g_{\mathcal A}$ for the true density of the evaluation
observations and let $q_{\mathcal B}$ be their training-based
reference density. For every $M_k\in\mathcal M_0$,
\[
  T_n^{\mathrm{UMCS}}(k)
  =\dfrac{q_{\mathcal B}(Y_{\mathcal A})}
      {\sup_{\lambda\in\Lambda_k}
         p^k_{\mathcal A}(Y_{\mathcal A};\lambda)}
  \leq
  \dfrac{q_{\mathcal B}(Y_{\mathcal A})}
        {g_{\mathcal A}(Y_{\mathcal A})}
  =:E_n
  \quad\text{almost surely}.
\]
The same upper bound applies to every correct model. Independence
of the two subsamples and normalization of $q_{\mathcal B}$ give
\[
  E_P[E_n\mid Y_{\mathcal B}]
  =\int_{\{g_{\mathcal A}>0\}}
       q_{\mathcal B}(y)\,d\mu_{\mathcal A}(y)
  \leq1.
\]
Consequently,
\[
  \begin{aligned}
  P\{\mathcal M_0\not\subseteq
          \mathcal C_n^{\mathrm{UMCS}}(\alpha)\}
  &\leq P(E_n>1/\alpha)\\
  &\leq\alpha E_P[E_n]\leq\alpha.
  \end{aligned}
\]
The first inequality uses the common upper bound, so no union
bound or multiplicity correction is required. The expectation
need not equal one: the reference density may assign mass outside
the support of $g_{\mathcal A}$. The argument also proves
conditional coverage given the training observations.

\section{Regularity conditions for Section~\ref{large_sample_properties}}
\label{regularity_conditions}

Throughout the large-sample analysis, $K$ and the model dimensions
$p_1,\ldots,p_K$ are fixed, and $Y_1,Y_2,\ldots$ are independent
with common distribution $P$ having density $g$ with respect to
a common dominating measure $\mu$.
Write
\[
  n_{\mathcal A}=\lfloor\gamma n\rfloor,
  \qquad n_{\mathcal B}=n-n_{\mathcal A},
  \qquad 0<\gamma<1,
\]
and take $\mathcal A=\{1,\ldots,n_{\mathcal A}\}$ and
$\mathcal B=\{n_{\mathcal A}+1,\ldots,n\}$.
We suppress their dependence on $n$.
For a sample indexed by $\mathcal S$, let
\[
  \ell_{\mathcal S}^k(\lambda)
  =\sum_{i\in\mathcal S}\log f_k(Y_i;\lambda),
  \qquad
  Q_k(\lambda)=E_g[\log f_k(Y;\lambda)].
\]
All maximizers used below are assumed to admit measurable choices.

For Proposition~\ref{prop_regular_correct_models} and its
calibration consequences, assume that
$\mathcal M_0=\{M_k\in\mathcal M:P\in M_k\}$ is nonempty
and has a largest correct model $M_{k_\star}$, in the sense that
$M_k\subseteq M_{k_\star}$ for every $M_k\in\mathcal M_0$.
Equivalent duplicate families are resolved by a fixed index order.
Write $p_\star=p_{k_\star}$,
$\Lambda_\star=\Lambda_{k_\star}$ and
$g=f_{k_\star}(\cdot;\lambda_0)$.
Every other correct model is represented by a closed parameter subset
of $\Lambda_\star$ and, in a smooth local coordinate system around
$\lambda_0$, by fixing $p_\star-p_k\geq0$ coordinates at
their true values. Thus its true parameter is an interior point in
the remaining $p_k$ coordinates. These restrictions are assumed to
have full rank.
For the expected-log-likelihood comparisons, assume also that
\[
  E_g|\log g(Y)|<\infty.
\]
The following are sufficient regularity conditions for the largest
correct model.
\begin{enumerate}
\item[(A1.1)] $\Lambda_\star$ is a compact subset of
$\mathbb R^{p_\star}$ and
$\lambda_0\in\operatorname{int}(\Lambda_\star)$.
\item[(A1.2)] The support of
$f_{k_\star}(\cdot;\lambda)$ is independent of $\lambda$, and
these densities are positive on a common set of full $g$-measure.
\item[(A1.3)] For $g$-almost every $y$,
$f_{k_\star}(y;\lambda)$ is continuous on $\Lambda_\star$
and twice continuously differentiable in a neighbourhood of
$\lambda_0$.
\item[(A1.4)] The first and second derivatives with respect to
$\lambda$ can be passed under the integral in
$\int f_{k_\star}(y;\lambda)\,d\mu(y)=1$ in a neighbourhood of
$\lambda_0$.
\item[(A1.5)] There is an integrable envelope $H$ such that every
entry of $\nabla_\lambda^2\log f_{k_\star}(y;\lambda)$ is
bounded in absolute value by $H(y)$, uniformly in a neighbourhood
of $\lambda_0$, with $E_gH(Y)<\infty$.
\item[(A1.6)] There is an integrable envelope $L$ such that
\[
  \sup_{\lambda\in\Lambda_\star}
  |\log f_{k_\star}(y;\lambda)-\log g(y)|
  \leq L(y),
  \qquad E_gL(Y)<\infty,
\]
for $g$-almost every $y$.
\item[(A1.7)] Equality of
$f_{k_\star}(\cdot;\lambda)$ and
$f_{k_\star}(\cdot;\lambda')$ almost everywhere implies
$\lambda=\lambda'$.
\item[(A1.8)] The Fisher information matrix
\[
  \mathcal I_0
  =-E_g\left\{
     \nabla_\lambda^2\log f_{k_\star}(Y;\lambda_0)
   \right\}
\]
is positive definite.
\end{enumerate}

For each misspecified model $M_k$, assume the following.
\begin{enumerate}
\item[(A2.1)] $\Lambda_k$ is a nonempty compact subset of
$\mathbb R^{p_k}$.
\item[(A2.2)] For $g$-almost every $y$,
$\log f_k(y;\lambda)$ is finite and continuous in
$\lambda\in\Lambda_k$.
\item[(A2.3)] There is an integrable envelope $L_k$ such that
\[
  \sup_{\lambda\in\Lambda_k}
  |\log f_k(y;\lambda)|\leq L_k(y),
  \qquad E_gL_k(Y)<\infty,
\]
for $g$-almost every $y$.
\end{enumerate}
The pointwise properties and envelope bounds are understood to hold
on common sets of full $g$-measure. Conditions (A1.1), (A1.3),
(A1.6) and (A1.7) yield strong consistency of the correct-model
maximum likelihood estimators. The local smoothness and information
conditions give their usual joint score and maximum-likelihood
expansions. Conditions (A2.1)--(A2.3) concern maximized likelihood
values; uniqueness of a misspecified model's KL minimizer is not
required.

For Theorem~\ref{thm_wrong_models} and
Corollary~\ref{cor_confidence_set_consistency}, retain the
i.i.d.\ sampling, fixed finite candidate collection and
split setup above. Assume that $\mathcal M_0\ne\varnothing$,
$E_g|\log g(Y)|<\infty$, and that conditions
(A2.1)--(A2.3) hold for every candidate family, whether
correctly specified or misspecified. The fitted likelihood
maxima are assumed to exist and admit measurable choices.
These likelihood conditions for exclusion and consistency
do not impose nesting or the existence of a largest correct
family.

\section{Supporting likelihood results}
\label{appendix_supporting_lemmas}
This section uses the nested-model regularity conditions
for Proposition~\ref{prop_regular_correct_models}.
For the largest correct model, (A1.6) and
$E_g|\log g(Y)|<\infty$ imply the absolute envelope
\[
  \sup_{\lambda\in\Lambda_\star}
  |\log f_{k_\star}(Y;\lambda)|
  \leq L(Y)+|\log g(Y)|.
\]
The uniform strong law therefore applies to that model and, by
(A2.1)--(A2.3), to every misspecified model. In particular, if
\[
  R_{k,m}(\lambda)
  =\dfrac1m\sum_{i=1}^m\log f_k(Y_i;\lambda)-Q_k(\lambda),
\]
then $\sup_{\lambda\in\Lambda_k}|R_{k,m}(\lambda)|
\xrightarrow{\mathrm{a.s.}}0$ for each of these models.
The evaluation block is a prefix. For the training block,
\[
  \dfrac{\ell_{\mathcal B}^k(\lambda)}{n_{\mathcal B}}
  -Q_k(\lambda)
  =\dfrac{n}{n_{\mathcal B}}R_{k,n}(\lambda)
   -\dfrac{n_{\mathcal A}}{n_{\mathcal B}}
      R_{k,n_{\mathcal A}}(\lambda).
\]
Since both coefficients stay bounded, the corresponding uniform
strong law also holds for the moving training block.

\begin{lemma}[Separation of maximized likelihoods]
\label{lemma_choose_correct}
Under the preceding assumptions, for each misspecified model
$M_k$ define
\[
  \Delta_k
  =E_g\log g(Y)-\max_{\lambda\in\Lambda_k}Q_k(\lambda).
\]
Then $0<\Delta_k<\infty$, and for
$\mathcal S\in\{\mathcal A,\mathcal B\}$,
\[
  \dfrac1{n_{\mathcal S}}
  \left\{
    \ell_{\mathcal S}^{k_\star}
      (\widehat\lambda_{\mathcal S}^{k_\star})
    -\ell_{\mathcal S}^k
      (\widehat\lambda_{\mathcal S}^k)
  \right\}
  \xrightarrow{\mathrm{a.s.}}\Delta_k.
\]
\end{lemma}

\begin{proof}
Dominated convergence makes $Q_k$ continuous on its compact
parameter set, so a maximizer $\lambda_k^\star$ exists. The
integrability assumptions give
\[
  \Delta_k
  =D_{\mathrm{KL}}\{g,f_k(\cdot;\lambda_k^\star)\}>0,
\]
because $P\notin M_k$. For the correct model, the maximal expected
log likelihood is $E_g\log g(Y)$. For either sample block, the
inequality
\[
  \left|
    \dfrac{\ell_{\mathcal S}^k
      (\widehat\lambda_{\mathcal S}^k)}{n_{\mathcal S}}
      -\max_{\lambda\in\Lambda_k}Q_k(\lambda)
  \right|
  \leq
  \sup_{\lambda\in\Lambda_k}
  \left|
    \dfrac{\ell_{\mathcal S}^k(\lambda)}{n_{\mathcal S}}
    -Q_k(\lambda)
  \right|
\]
and the uniform strong laws establish the claim by subtraction.
The same inequality applies to $k_\star$.
\end{proof}

In selecting the training reference, resolve equal maximized
likelihoods by favouring containing model families: first discard
any tied model properly contained in another tied model, then resolve
remaining ties by a fixed index order. This is a deterministic rule
that does not depend on the unknown correct-model set.
Lemma~\ref{lemma_choose_correct} and fixed $K$ imply that, for all
sufficiently large $n$, no misspecified candidate maximizes the
training likelihood, almost surely. Among the correct models,
nesting gives
\[
  \ell_{\mathcal B}^{k_\star}
    (\widehat\lambda_{\mathcal B}^{k_\star})
  \geq
  \ell_{\mathcal B}^k(\widehat\lambda_{\mathcal B}^k),
\]
and the tie rule favours the largest family, with $k_\star$
chosen by the fixed index order if that family has duplicate labels.
Hence
\[
  \widehat k_n=k_\star
  \quad\text{for all sufficiently large }n,
  \quad\text{almost surely}.
\]
Consequently, replacing $\widehat k_n$ by $k_\star$ preserves
the almost-sure limits and weak limits used in Section~\ref{large_sample_properties}.

\section{Proof of Proposition~\ref{prop_regular_correct_models}}
\label{proof_prop_regular_correct_models}
\label{proof_thm_regular_correct_models}
\label{proof_thm_one_correct_model}
\label{proof_thm_multiple_correct_models}

The fixed-reference limiting law is the null split chi-square
distribution of
\citet[Theorem~3.1, Definition~3.3 and Remark~3.7]{10.1214/22-EJS2099}.
We derive it under the regularity conditions in
Section~\ref{regularity_conditions} and then account for the
selected UMCS reference.

Fix $M_k\in\mathcal M_0$. Work initially with the fixed largest
correct model $M_{k_\star}$ and suppress its model index.
Write $\lambda_0$ for its true parameter, $\mathcal I_0$ for
its Fisher information per observation, and
$\rho_n=n_{\mathcal A}/n_{\mathcal B}\to
\rho=\gamma/(1-\gamma)$.
Throughout this proof, $\mathcal I_0^{1/2}$ denotes the
unique symmetric positive-definite square root of
$\mathcal I_0$, and $\mathcal I_0^{-1/2}$ denotes its inverse.
Let $\widehat\lambda_{\mathcal B}$ be its training MLE and
$\widehat\lambda_{\mathcal A,k}$ its evaluation MLE constrained
to $M_k$, both represented in the largest model's coordinates.
Define the fixed-reference statistic
\[
  \widetilde S_n(k)
  =2\ell_{\mathcal A}(\widehat\lambda_{\mathcal B})
   -2\ell_{\mathcal A}(\widehat\lambda_{\mathcal A,k}).
\]

Differentiation under the integral and the information identity
give a mean-zero score with covariance $\mathcal I_0$.
For $\mathcal S\in\{\mathcal A,\mathcal B\}$, define
\[
  U_{\mathcal S,n}
  =n_{\mathcal S}^{-1/2}\mathcal I_0^{-1/2}
     \nabla\ell_{\mathcal S}(\lambda_0).
\]
Independence of the two samples and the score central limit
theorem imply
\[
  (U_{\mathcal A,n},U_{\mathcal B,n})
  \xrightarrow{d}(Z_{\mathcal A},Z_{\mathcal B}),
  \qquad
  Z_{\mathcal A},Z_{\mathcal B}
  \stackrel{\mathrm{ind}}{\sim}N_{p_\star}(0,I_{p_\star}).
\]
Conditions (A1.3) and (A1.5) yield a uniform strong law for
the likelihood Hessian on a sufficiently small closed
neighbourhood of $\lambda_0$. Together with consistency and
continuity of its expectation, this makes the normalized
Hessian along the relevant estimator segments converge to
$-\mathcal I_0$. The score equation holds eventually at an
interior MLE. Its Taylor expansion gives the usual
$\sqrt{n_{\mathcal S}}$ MLE expansion, and a further Taylor
expansion of the likelihood gives, uniformly for bounded $h$,
\begin{equation}
  \ell_{\mathcal A}
   \left(\lambda_0+n_{\mathcal A}^{-1/2}
                    \mathcal I_0^{-1/2}h\right)
  -\ell_{\mathcal A}(\lambda_0)
  =h^\top U_{\mathcal A,n}-\dfrac12\|h\|^2+o_P(1).
  \label{eq:s23-local-quadratic-likelihood}
\end{equation}
In particular,
\[
  \sqrt{n_{\mathcal A}}\,\mathcal I_0^{1/2}
  (\widehat\lambda_{\mathcal B}-\lambda_0)
  =\sqrt{\rho_n}\,U_{\mathcal B,n}+o_P(1).
\]
This local parameter is bounded in probability, so
\eqref{eq:s23-local-quadratic-likelihood} yields
\begin{equation}
  2\{\ell_{\mathcal A}(\widehat\lambda_{\mathcal B})
         -\ell_{\mathcal A}(\lambda_0)\}
  =2\sqrt{\rho_n}\,U_{\mathcal A,n}^{\top}U_{\mathcal B,n}
   -\rho_n\|U_{\mathcal B,n}\|^2+o_P(1).
  \label{eq:s23-training-evaluation-expansion}
\end{equation}

Let $\mathcal T_k$ be the tangent space of $M_k$ at
$\lambda_0$ in the largest model's coordinates, and let
$P_k$ be the orthogonal projector onto
$\mathcal I_0^{1/2}\mathcal T_k$. Its rank is $p_k$.
Applying the score expansion in regular local coordinates
of $M_k$ gives
\[
  \sqrt{n_{\mathcal A}}\,\mathcal I_0^{1/2}
  (\widehat\lambda_{\mathcal A,k}-\lambda_0)
  =
  P_kU_{\mathcal A,n}+o_P(1).
\]
Substituting this expansion into
\eqref{eq:s23-local-quadratic-likelihood} and using
$P_k^\top=P_k=P_k^2$ yields
\begin{equation}
  2\{\ell_{\mathcal A}(\widehat\lambda_{\mathcal A,k})
       -\ell_{\mathcal A}(\lambda_0)\}
  =
  \|P_kU_{\mathcal A,n}\|^2+o_P(1).
  \label{eq:s23-restricted-evaluation-expansion}
\end{equation}
Subtracting \eqref{eq:s23-restricted-evaluation-expansion}
from \eqref{eq:s23-training-evaluation-expansion} and applying
the joint score limit gives
\begin{align*}
  \widetilde S_n(k)
  &\xrightarrow{d}
  2\sqrt\rho\,Z_{\mathcal A}^{\top}Z_{\mathcal B}
  -\rho\|Z_{\mathcal B}\|^2-\|P_kZ_{\mathcal A}\|^2\\
  &=\|(I_{p_\star}-P_k)Z_{\mathcal A}\|^2
    -\|Z_{\mathcal A}-\sqrt\rho\,Z_{\mathcal B}\|^2.
\end{align*}
Set $q_k=p_\star-p_k$. An orthogonal rotation makes
$I_{p_\star}-P_k=\operatorname{diag}(I_{q_k},0_{p_k})$
without changing the joint law of the two standard normal
vectors. The fixed-reference limit is therefore
\begin{equation}
  L_k=\|Z_{\mathcal A,[q_k]}\|^2
      -\|Z_{\mathcal A}-\sqrt\rho\,Z_{\mathcal B}\|^2.
  \label{eq:s23-split-chi-square-limit}
\end{equation}

By Lemma~\ref{lemma_choose_correct} and the stated tie rule,
$P(\widehat k_n=k_\star)\to1$.
On $\{\widehat k_n=k_\star\}$,
$2\log T_n^{\mathrm{UMCS}}(k)=\widetilde S_n(k)$, using the
same candidate-specific fitted parameters. Hence, for every
$\varepsilon>0$,
\[
  P\left\{
    \left|2\log T_n^{\mathrm{UMCS}}(k)
          -\widetilde S_n(k)\right|>\varepsilon
  \right\}
  \leq P(\widehat k_n\ne k_\star)\longrightarrow0.
\]
The limit thus transfers to the selected-reference UMCS
statistic. This is an unconditional asymptotic-equivalence
argument; convergence of reference selection in probability
already suffices.

When $q_k=0$, the first squared norm vanishes and the remaining
Gaussian difference has covariance
$(1+\rho)I_{p_\star}=I_{p_\star}/(1-\gamma)$. Thus
\[
  L_k\overset{d}{=}
  -\dfrac{1}{1-\gamma}\chi^2_{p_\star}.
\]
For $p_\star>0$, this is equivalently
$-\operatorname{Gamma}\{p_\star/2,2/(1-\gamma)\}$ under the
shape--scale parameterization.
The rotation may depend on $k$, so the displayed representation
is a marginal law for each fixed candidate and does not assert
independence across candidates.

\subsection{An equivalent spectral representation}
\label{subsec:s23-spectral-representation}

For completeness, \eqref{eq:s23-split-chi-square-limit}
can be expressed using independent chi-square variables.
Set
\[
a_\gamma
=\dfrac{\sqrt{\rho^2+4\rho}-\rho}{2},
\qquad
b_\gamma
=\dfrac{\sqrt{\rho^2+4\rho}+\rho}{2}.
\]
Each of the first $q_k$ coordinate pairs contributes
$2\sqrt\rho\,XY-\rho Y^2$, whose quadratic-form matrix is
\[
\begin{pmatrix}
0&\sqrt\rho\\
\sqrt\rho&-\rho
\end{pmatrix}.
\]
Its eigenvalues are $a_\gamma$ and $-b_\gamma$.
The remaining $p_k$ coordinate pairs contribute
$-(X-\sqrt\rho Y)^2$.
Orthogonal diagonalization therefore gives
\begin{equation}
L_k\overset{d}{=}
a_\gamma U_k-b_\gamma V_k
-\dfrac{1}{1-\gamma}W_k,
\label{eq:s23-spectral-law}
\end{equation}
where $U_k,V_k\sim\chi^2_{q_k}$ and
$W_k\sim\chi^2_{p_k}$ are mutually independent for each
fixed $k$. We use the convention $\chi_0^2=0$.
This is an equivalent representation of the null
split-chi-square distribution, rather than an additional
asymptotic assumption.

\subsection{Connection with the information-matrix representation}
\label{subsec:s23-matrix-representation}

The limit also admits an information-matrix representation.
For a fixed candidate $k$, suppose local coordinates are
$\lambda=(\varphi,\eta)$, where
$\varphi\in\mathbb R^{q_k}$ and
$\eta\in\mathbb R^{p_k}$, and $M_k$ is obtained by fixing
$\varphi=\varphi_0$.
Partition the information matrix as
\[
\mathcal I_0=
\begin{pmatrix}A&B\\B^\top&C\end{pmatrix},
\]
where $A$ is $q_k\times q_k$, $B$ is $q_k\times p_k$
and $C$ is $p_k\times p_k$.
Define
\begin{equation*}
H=
\begin{pmatrix}
-D&0&0\\
0&A&B\\
0&B^\top&C
\end{pmatrix},
\qquad
D=A-BC^{-1}B^\top.
\end{equation*}
Empty blocks are omitted when $p_k=0$ or $q_k=0$.
The constrained-MLE expansion is
\[
\widehat\eta_{\mathcal A,\varphi_0}
-\widehat\eta_{\mathcal A}
=-C^{-1}B^\top(\varphi_0-\widehat\varphi_{\mathcal A})
 +o_P(n^{-1/2}).
\]
Consequently, with
\[
V_n=\sqrt n
\begin{pmatrix}
\widehat\varphi_{\mathcal A}-\varphi_0\\
\widehat\varphi_{\mathcal A}-\widehat\varphi_{\mathcal B}\\
\widehat\eta_{\mathcal A}-\widehat\eta_{\mathcal B}
\end{pmatrix},
\]
the same local likelihood expansions give
\[
2\log T_n^{\mathrm{UMCS}}(k)
=-\gamma V_n^\top H V_n+o_P(1).
\]
The joint MLE limit and block inversion of $\mathcal I_0$
yield $V_n\xrightarrow{d} N_{2q_k+p_k}(0,G)$, where
\begin{equation*}
G=\gamma^{-1}
\begin{pmatrix}
D^{-1}
&D^{-1}
&-D^{-1}BC^{-1}\\[3pt]
D^{-1}
&\dfrac{D^{-1}}{1-\gamma}
&-\dfrac{D^{-1}BC^{-1}}{1-\gamma}\\[8pt]
-C^{-1}B^\top D^{-1}
&-\dfrac{C^{-1}B^\top D^{-1}}{1-\gamma}
&\dfrac{C^{-1}+C^{-1}B^\top D^{-1}BC^{-1}}{1-\gamma}
\end{pmatrix}.
\end{equation*}
For $Z\sim N_{2q_k+p_k}(0,I_{2q_k+p_k})$ and the
symmetric positive-definite square root $G^{1/2}$,
\begin{equation}
L_k\overset{d}{=}
-\gamma Z^\top G^{1/2}HG^{1/2}Z.
\label{eq:s23-equivalent-matrix-law}
\end{equation}
Thus \eqref{eq:s23-equivalent-matrix-law},
\eqref{eq:s23-split-chi-square-limit} and
\eqref{eq:s23-spectral-law} describe the same distribution.
In particular, the eigenvalues of
$-\gamma G^{1/2}HG^{1/2}$ are $a_\gamma$ with
multiplicity $q_k$, $-b_\gamma$ with multiplicity $q_k$,
and $-1/(1-\gamma)$ with multiplicity $p_k$.

\section{Proof of Theorem~\ref{thm_wrong_models}}
\label{proof_thm_wrong_models}

For each candidate $M_j$, define
\[
 Q_j^\star
 =\max_{\lambda\in\Lambda_j}Q_j(\lambda),
 \qquad
 Q_0=E_g\{\log g(Y)\}.
\]
Conditions (A2.1)--(A2.3), imposed on every candidate,
ensure that $Q_j$ is finite and continuous on its compact
parameter set. Thus $Q_j^\star$ is attained.
The KL identity gives $Q_j^\star=Q_0$ for
$M_j\in\mathcal M_0$ and
$\Delta_j=Q_0-Q_j^\star>0$ for
$M_j\notin\mathcal M_0$.

For $\mathcal S\in\{\mathcal A,\mathcal B\}$, put
\[
 \varepsilon_{\mathcal S,j,n}
 =
 \sup_{\lambda\in\Lambda_j}
 \left|
   \dfrac{\ell_{\mathcal S}^j(\lambda)}{n_{\mathcal S}}
   -Q_j(\lambda)
 \right|.
\]
The uniform strong law, with the training block written
as a difference of two prefixes, gives
$\varepsilon_{\mathcal S,j,n}\to0$ almost surely.
Consequently,
\[
 \left|
   \dfrac{\widehat\ell_{\mathcal B}^j}{n_{\mathcal B}}
   -Q_j^\star
 \right|
 \leq\varepsilon_{\mathcal B,j,n}.
\]
Since the candidate collection is finite and every
misspecified family has a strictly positive KL gap,
the selected reference belongs to $\mathcal M_0$
for all sufficiently large $n$, almost surely.

For every candidate $j$, maximization on the training
sample also gives
\[
 0\leq
 Q_j^\star-Q_j(\widehat\lambda_{\mathcal B}^j)
 \leq2\varepsilon_{\mathcal B,j,n}.
\]
It follows that
\[
 \left|
   \dfrac{
     \ell_{\mathcal A}^j(\widehat\lambda_{\mathcal B}^j)
   }{n_{\mathcal A}}
   -Q_j^\star
 \right|
 \leq
 \varepsilon_{\mathcal A,j,n}
 +2\varepsilon_{\mathcal B,j,n}
 \xrightarrow{\mathrm{a.s.}}0.
\]
Taking the maximum of these error bounds over the finite
candidate collection and using eventual correctness of
the selected reference yields
\[
 \dfrac{
   \ell_{\mathcal A}^{\widehat k_n}
     (\widehat\lambda_{\mathcal B}^{\widehat k_n})
 }{n_{\mathcal A}}
 \xrightarrow{\mathrm{a.s.}}Q_0.
\]
This conclusion does not require the selected index to
converge to a fixed correct candidate.

For a misspecified candidate $M_k$, the evaluation
uniform strong law gives
\[
 \dfrac{\widehat\ell_{\mathcal A}^k}{n_{\mathcal A}}
 \xrightarrow{\mathrm{a.s.}}Q_k^\star.
\]
Therefore,
\[
 \begin{aligned}
 \dfrac1n\log T_n^{\mathrm{UMCS}}(k)
 &=
 \dfrac{n_{\mathcal A}}n
 \left\{
   \dfrac{
     \ell_{\mathcal A}^{\widehat k_n}
       (\widehat\lambda_{\mathcal B}^{\widehat k_n})
   }{n_{\mathcal A}}
   -
   \dfrac{\widehat\ell_{\mathcal A}^k}{n_{\mathcal A}}
 \right\}\\
 &\xrightarrow{\mathrm{a.s.}}
 \gamma(Q_0-Q_k^\star)
 =\gamma\Delta_k>0.
 \end{aligned}
\]

\section{Proof of Corollary~\ref{cor_confidence_set_consistency}}
\label{proof_cor_confidence_set_consistency}

Let $\alpha_n\in(0,1)$ be deterministic, with $\alpha_n\to0$
and $\log(1/\alpha_n)=o(n)$.
By Theorem~\ref{thm_umcs_coverage},
\[
  P_g\{\mathcal M_0\not\subseteq
      \mathcal C_n^{\mathrm{UMCS}}(\alpha_n)\}
  \leq\alpha_n\longrightarrow0.
\]
For each misspecified model $M_k$,
Theorem~\ref{thm_wrong_models} gives
\[
  \dfrac1n\left\{
    \log T_n^{\mathrm{UMCS}}(k)-\log(1/\alpha_n)
  \right\}
  \xrightarrow{\mathrm{a.s.}}\gamma\Delta_k>0.
\]
Thus $M_k$ is excluded for all sufficiently large $n$, almost surely,
and in particular
$P_g\{M_k\in\mathcal C_n^{\mathrm{UMCS}}(\alpha_n)\}\to0$.
The union bound now yields
\[
  P_g\{\mathcal C_n^{\mathrm{UMCS}}(\alpha_n)
       \ne\mathcal M_0\}
  \leq\alpha_n
    +\sum_{k:M_k\notin\mathcal M_0}
       P_g\{M_k\in\mathcal C_n^{\mathrm{UMCS}}(\alpha_n)\}
  \longrightarrow0,
\]
because the number of candidate models is fixed.

\section{Exponential-moment calibration of UMCS-pen}
\label{appendix_asymptotic_umcs_relation_aic}

Fix a correct candidate $M_k$ under the assumptions of
Proposition~\ref{prop_regular_correct_models}, and write
$q_k=p_\star-p_k$ and $\rho=\gamma/(1-\gamma)$.
For independent standard normal variables
$X_1,\ldots,X_{p_\star},Y_1,\ldots,Y_{p_\star}$, its limiting
statistic has the representation
\[
  L_k\overset{d}{=}
  \sum_{j=1}^{q_k}
       (2\sqrt\rho\,X_jY_j-\rho Y_j^2)
  -\sum_{j=q_k+1}^{p_\star}
       (X_j-\sqrt\rho\,Y_j)^2,
\]
with empty sums equal to zero. For each $j\leq q_k$,
conditioning on $Y_j$ and using the standard normal moment-generating
function gives
\[
  E\left[
    \exp\left\{\sqrt\rho\,X_jY_j-\dfrac{\rho Y_j^2}{2}\right\}
    \,\middle|\,Y_j
  \right]
  =\exp(-\rho Y_j^2/2)\exp(\rho Y_j^2/2)=1.
\]
For each remaining coordinate,
$X_j-\sqrt\rho\,Y_j\sim N(0,1+\rho)$, and hence
\[
  E\left[
    \exp\left\{-\dfrac{(X_j-\sqrt\rho\,Y_j)^2}{2}\right\}
  \right]
  =(2+\rho)^{-1/2}.
\]
The coordinate pairs are independent, so multiplication yields
\[
  E\{\exp(L_k/2)\}
  =(2+\rho)^{-p_k/2}
  =\left(\dfrac{1-\gamma}{2-\gamma}\right)^{p_k/2},
\]
proving \eqref{eq:umcs-limiting-exp-moment}.
In particular, with
$c_\gamma=\log\{(2-\gamma)/(1-\gamma)\}$,
\[
  E\left[\exp\left\{\dfrac{L_k+p_kc_\gamma}{2}\right\}\right]=1.
\]
Markov's inequality therefore gives
\[
  P\{L_k+p_kc_\gamma>2\log(1/\alpha)\}\leq\alpha.
\]
By Proposition~\ref{prop_regular_correct_models},
\[
  2\log T_n^{\mathrm{UMCSpen}}(k)
  \xrightarrow{d}L_k+p_kc_\gamma.
\]
For $p_\star>0$, the limiting distribution is continuous:
when $q_k=0$ it is a shifted negative scaled chi-square law,
and when $q_k>0$ this follows from the spectral representation
in Supplementary Section~\ref{subsec:s23-spectral-representation}.
When $p_\star=0$, the limit is zero and
$2\log(1/\alpha)>0$ is still a continuity point.
Convergence of the distribution functions at the threshold
thus establishes \eqref{asymptotic_umcs_relation_aic}.

This calculation applies Markov's inequality to the limiting
random variable. It does not interchange expectation and weak
convergence, and it does not assert that
$T_n^{\mathrm{UMCSpen}}(k)$ is an $e$-variable in finite samples.
The bound concerns each specified correct candidate separately;
simultaneous coverage at the same level does not follow from
these marginal bounds.

At an equal split, $c_{1/2}=\log3$, so the adjustment is
$p_k\log3$. At the exact value
$\gamma_\star=(e^2-2)/(e^2-1)$, it is $2p_k$.
The finite-sample ranking identity follows from using the fixed penalty coefficient \(c_{\gamma_\star}=2\).

\section{Finite-sample validity of UMCS in
  Example~\ref{example_umcs_better_than_ba}}
\label{justify_dependence_in_example}

For this example, define $0/0=1$ and $a/0=+\infty$ for
$a>0$ in the likelihood-ratio statistics. These conventions
affect neither the calculations at the specified boundary
parameter nor the argument below under $M_2$. Where both
log likelihoods are $-\infty$, define the log statistic through
this likelihood ratio.

Let $\phi$ be the standard normal density. On the event that
all evaluation binary observations are zero, write
\[
  p_{0,\mathcal A}(x)
    =\prod_{i\in\mathcal A}\phi(x_i),
  \qquad
  p_{1,\mathcal A}(x)
    =\prod_{i\in\mathcal A}\phi(x_i-1).
\]
Under $M_2$, all binary observations are zero almost surely,
and the marginal density of $X_{\mathcal A}$ is
\[
  q_{\mathcal A}(x)
  =e^{-4}p_{0,\mathcal A}(x)
    +(1-e^{-4})p_{1,\mathcal A}(x).
\]
This is a mixture of two product densities, because $H$ is
shared by the entire dataset.

If $M_1$ is selected as reference, its training Bernoulli
parameter estimates are zero and its reference evaluation
density is $p_{0,\mathcal A}$. If $M_2$ is selected, the reference
and candidate evaluation densities both equal $q_{\mathcal A}$.
Consequently, under $M_2$,
\[
  T_n^{\mathrm{UMCS}}(2)
  =\begin{cases}
     \dfrac{p_{0,\mathcal A}(X_{\mathcal A})}
           {q_{\mathcal A}(X_{\mathcal A})},&\widehat k_n=1,\\[8pt]
     1,&\widehat k_n=2.
    \end{cases}
\]
Since $1/\alpha>1$,
\[
  \{T_n^{\mathrm{UMCS}}(2)>1/\alpha\}
  \subseteq
  \left\{
    \dfrac{p_{0,\mathcal A}(X_{\mathcal A})}
          {q_{\mathcal A}(X_{\mathcal A})}>1/\alpha
  \right\}.
\]
Furthermore,
\[
  E_{M_2}\left\{
    \dfrac{p_{0,\mathcal A}(X_{\mathcal A})}
          {q_{\mathcal A}(X_{\mathcal A})}\right\}
  =\int_{\mathbb R^{|\mathcal A|}}
      q_{\mathcal A}(x)
      \dfrac{p_{0,\mathcal A}(x)}{q_{\mathcal A}(x)}\,dx
  =1.
\]
Thus Markov's inequality gives
\[
  \begin{aligned}
  P_{M_2}\{M_2\notin\mathcal C_n^{\mathrm{UMCS}}(\alpha)\}
  &\leq
    P_{M_2}\left\{
      \dfrac{p_{0,\mathcal A}(X_{\mathcal A})}
            {q_{\mathcal A}(X_{\mathcal A})}>1/\alpha
    \right\}\\
  &\leq\alpha.
  \end{aligned}
\]
This direct unconditional coverage argument does not assume
independence of the two subsamples under $M_2$. It establishes
coverage without asserting that the selected statistic
$T_n^{\mathrm{UMCS}}(2)$ itself has expectation at most one.
Under every distribution in $M_1$, the subsamples are independent,
so Theorem~\ref{thm_umcs_coverage} supplies the corresponding
coverage guarantee.

\section{Proof of Proposition~\ref{sufficient_conditions_for_umcs_better}}
\label{proof_sufficient_conditions_for_umcs_better}

On $\{B_n>0\}$, the training likelihood selects $M_1$ as
the reference, irrespective of how ties are resolved. The selected
reference is retained because
\[
 \ell_{\mathcal A}^{1}(\widehat\lambda_{\mathcal B}^{1})
 \le\widehat\ell_{\mathcal A}^{\,1}.
\]
On the same event, $\log T_n^{\mathrm{UMCS}}(2)=W_n$.
Thus $W_n>\tau_n$ excludes $M_2$, giving the singleton
$\{M_1\}$.

For the AIC procedures,
\[
 \mathrm{AIC}_{1,n}-\mathrm{AIC}_{2,n}
 =2(p_1-p_2)-2G_n=2(d-G_n).
\]
If $G_n<d-\kappa_n$, this difference is greater than
$2\kappa_n\ge c_n>0$. Hence $M_2$ has the smaller AIC
and ordinal AIC retains only $M_2$. Its Akaike weight is
\[
 w_{2,n}=\dfrac{1}{1+\exp\{-(d-G_n)\}}.
\]
The inequality
$d-G_n>\log\{(1-\alpha_n)/\alpha_n\}$ gives
$w_{2,n}>1-\alpha_n$. Since $M_2$ is first in the weight
ordering, CAW also retains only $M_2$. The positive ordinal
cutoff ensures this ordering even when $\alpha_n\ge1/2$.
These observations prove the event inclusion. Applying the union
bound to its complement and using nonnegativity of probabilities
gives \eqref{eq:opposition-finite-bound}.

For completeness, if CAW stops when the cumulative weight is
\emph{at least} its target, the exact event is
\[
 \mathcal O_n=
 \left\{
 \widehat k_n=1,\quad W_n>\tau_n,\quad
 d-G_n>\dfrac{c_n}{2},\quad
 d-G_n\ge\log\dfrac{1-\alpha_n}{\alpha_n}
 \right\}.
\]
The strict sufficient conditions in the proposition avoid the
need to distinguish training ties and equality at the CAW threshold.
The comparison bound itself does not assert UMCS coverage under
arbitrary dependence; the coverage theorem retains its own assumptions.

\subsection{Random-limit consequences}
\label{sec:opposition-random-limits}

Fix $\alpha\in(0,1)$ and $c>0$, and put
\[
 \tau=\log(1/\alpha),\qquad
 \kappa=\max\left\{\dfrac c2,
                 \log\dfrac{1-\alpha}{\alpha}\right\}.
\]
Suppose that
\[
 G_n\xrightarrow{d}G,\qquad
 B_n\xrightarrow{d}B,\qquad
 W_n\xrightarrow{d}W,
\]
where the limits are finite and satisfy
\[
 P(G<d-\kappa)=P(B>0)=P(W>\tau)=1.
\]
Then $P(\mathcal O_n)\to1$ for $\alpha_n=\alpha$ and
$c_n=c$. Indeed, the closed-set form of the Portmanteau theorem
gives
\[
\begin{aligned}
 \limsup_{n\to\infty}P(B_n\le0)
 &\le P(B\le0)=0,\\
 \limsup_{n\to\infty}P(W_n\le\tau)
 &\le P(W\le\tau)=0,\\
 \limsup_{n\to\infty}P(G_n\ge d-\kappa)
 &\le P(G\ge d-\kappa)=0.
\end{aligned}
\]
Equation~\eqref{eq:opposition-finite-bound} proves the claim.
Joint convergence of the three contrasts is unnecessary for
this probability-one conclusion. When the limiting variables
are represented on a common probability space, the three
probability-one conditions are equivalent to
\[
 P\{B>0,\ W>\tau,\ d-G>\kappa\}=1.
\]
The constant-limit conditions $G_n\xrightarrow{P}h$,
$B_n\xrightarrow{P}b>0$, and
$W_n\xrightarrow{P}v>\tau$, with $d-h>\kappa$, are
a special case.

For a probability bound below one, joint convergence can give
a sharper consequence. If
\[
 (G_n,B_n,W_n)\xrightarrow{d}(G,B,W),
\]
the open-set form of the Portmanteau theorem gives
\[
 \liminf_{n\to\infty}P(\mathcal O_n)
 \ge P\{B>0,\ W>\tau,\ G<d-\kappa\}.
\]
Without joint convergence, the marginal limits still give the bound
\[
 \liminf_{n\to\infty}P(\mathcal O_n)
 \ge\left[
 1-P(B\le0)-P(W\le\tau)-P(G\ge d-\kappa)
 \right]_+.
\]

For varying $\alpha_n$ and $c_n$, it is sufficient that the three
failure probabilities in \eqref{eq:opposition-finite-bound}
vanish. One sufficient route is to establish marginal convergence of
$B_n$, $W_n-\tau_n$ and $d-G_n-\kappa_n$ to limits that
are strictly positive almost surely. If $\alpha_n\to0$,
then $\tau_n\to\infty$; a finite weak limit of $W_n$
alone cannot meet the required moving threshold.

\section{Proof of Theorem~\ref{impossible_separation}}
\label{proof_impossible_separation}

Fix $n$ and write $a=a_n$, $b=b_n$ and
$r=\log(1/\alpha)>0$. Take an i.i.d. training block
$Y_{\mathcal B}$ of size $b$ and $j$ mutually independent
evaluation blocks $Y_{\mathcal A_1},\ldots,Y_{\mathcal A_j}$,
each of size $a$, independently of the training block.
Use the same measurable reference-selection and fitting rules
as in the original construction. For $\ell=1,\ldots,j$, let
$F_\ell$ be the event that UMCS applied to
$(Y_{\mathcal B},Y_{\mathcal A_\ell})$ returns $\{M_1\}$.
Every such pair has the distribution of the original
training--evaluation pair. Therefore $P(F_\ell)=\pi_n$.

Conditionally on $Y_{\mathcal B}$, the events $F_\ell$ are
independent and have a common conditional probability
$u_n(Y_{\mathcal B})$. Jensen's inequality gives
\[
 P\left(\bigcap_{\ell=1}^jF_\ell\right)
 =E\{u_n(Y_{\mathcal B})^j\}
 \ge\{E u_n(Y_{\mathcal B})\}^j
 =\pi_n^j.
\]
The conditional independence is essential: the events share
their fitted training reference and need not be independent
unconditionally.

The selected reference is always retained by UMCS. Hence on
$\bigcap_{\ell=1}^jF_\ell$ the common training reference is
$M_1$, so
\[
 \widehat\ell_{\mathcal B}^{\,1}
 \ge\widehat\ell_{\mathcal B}^{\,2},
 \qquad
 \ell_{\mathcal A_\ell}^{1}
       (\widehat\lambda_{\mathcal B}^{1})
 -\widehat\ell_{\mathcal A_\ell}^{\,2}>r,
 \quad \ell=1,\ldots,j.
\]
The pooled sample has size $m_n=b+ja$. Product likelihoods give
\[
 \widehat\ell_{m_n}^{\,1}
 \ge\widehat\ell_{\mathcal B}^{\,1}
   +\sum_{\ell=1}^j
      \ell_{\mathcal A_\ell}^{1}
          (\widehat\lambda_{\mathcal B}^{1}),
 \qquad
 \widehat\ell_{m_n}^{\,2}
 \le\widehat\ell_{\mathcal B}^{\,2}
   +\sum_{\ell=1}^j\widehat\ell_{\mathcal A_\ell}^{\,2}.
\]
The first inequality evaluates the pooled $M_1$ likelihood at
one common parameter, the training MLE. The second bounds a
maximum over a common parameter by the sum of separate maxima.
Subtracting gives, on the same event,
$$
 \widehat\ell_{m_n}^{\,1}-\widehat\ell_{m_n}^{\,2}
 \ge \widehat\ell_{\mathcal B}^{\,1}
          -\widehat\ell_{\mathcal B}^{\,2}
 +\sum_{\ell=1}^j
  \left\{
  \ell_{\mathcal A_\ell}^{1}(\widehat\lambda_{\mathcal B}^{1})
       -\widehat\ell_{\mathcal A_\ell}^{\,2}
  \right\}
 >jr.
$$
Consequently,
\begin{equation}
 P\left\{
   \widehat\ell_{m_n}^{\,1}-\widehat\ell_{m_n}^{\,2}
       >j\log(1/\alpha)
   \right\}\ge\pi_n^j.
 \label{eq:iid-pooled-likelihood-bound}
\end{equation}

On this likelihood event,
\[
 \mathrm{AIC}_{2,m_n}-\mathrm{AIC}_{1,m_n}
 =2(\widehat\ell_{m_n}^{\,1}-\widehat\ell_{m_n}^{\,2})-2d
 >2jr-2d>2\kappa_{\beta,c},
\]
where the last inequality uses \eqref{eq:iid-block-threshold}.
Since $2\kappa_{\beta,c}\ge c>0$, ordinal AIC returns
$\{M_1\}$. Moreover, $M_1$ is first in the Akaike-weight
ordering and its weight exceeds $1-\beta$, so CAW also returns
$\{M_1\}$. This proves \eqref{eq:iid-quantitative-bound}.
For either procedure, the events of returning $\{M_1\}$ and
$\{M_2\}$ are disjoint, yielding the wrong-singleton upper bound.

Finally, $m_n=b_n+ja_n\ge n\to\infty$. If either AIC rule
returns $\{M_2\}$ with probability tending to one along the
full sequence of sample sizes, it does so along $m_n$, and
\[
 0\le\pi_n^j
 \le1-P\{\mathcal C_{m_n}^{\mathrm{BA}}=\{M_2\}\}
 \longrightarrow0.
\]
Because $j$ is fixed, $\pi_n\to0$, proving the final assertion.

\subsection{Further quantitative consequences}

For any $\pi_0\in[0,1]$, \eqref{eq:iid-quantitative-bound}
implies
\[
 \liminf_{n\to\infty}\pi_n\ge\pi_0
 \quad\Longrightarrow\quad
 \liminf_{n\to\infty}
 P\left\{
   \mathcal C_{m_n}^{\mathrm{ordinal}}(c)
   =\mathcal C_{m_n}^{\mathrm{CAW}}(\beta)=\{M_1\}
 \right\}\ge\pi_0^j.
\]
In particular, $\pi_n\to1$ gives correct singleton selection
by both AIC rules along $m_n$, recovering the earlier
opposing-singleton impossibility statement.

There is also a slightly sharper finite-sample bound. Put
$s_n=P(\widehat k_n=1)$. The conditional probability
$u_n(Y_{\mathcal B})$ above is zero unless the training
reference is $M_1$. When $s_n>0$, conditional Jensen gives
\[
\begin{aligned}
 E\{u_n(Y_{\mathcal B})^j\}
 &=s_n E\{u_n(Y_{\mathcal B})^j\mid\widehat k_n=1\}\\
 &\ge s_n
     \{E[u_n(Y_{\mathcal B})\mid\widehat k_n=1]\}^j
 =\dfrac{\pi_n^j}{s_n^{j-1}}\ge\pi_n^j.
\end{aligned}
\]
Thus $\pi_n^j/s_n^{j-1}$ can replace $\pi_n^j$ in
\eqref{eq:iid-pooled-likelihood-bound} and
\eqref{eq:iid-quantitative-bound}; interpret the replacement
as zero when $s_n=0$.

\subsection{Varying significance levels and cutoffs}
\label{sec:iid-varying-thresholds}

The block argument is finite-sample and permits deterministic
$\alpha_n\in(0,1)$ and positive integers $j_n$. Put
\[
 \pi_n=P\{\mathcal C_n^{\mathrm{UMCS}}(\alpha_n)=\{M_1\}\},
 \qquad m_n=b_n+j_na_n.
\]
Suppose that at sample size $m$ the ordinal cutoff is $c_m>0$
and the CAW target is $1-\beta_m$, where $\beta_m\in(0,1)$.
If
\[
 j_n\log(1/\alpha_n)-d>
 \max\left\{
     \dfrac{c_{m_n}}{2},
     \log\dfrac{1-\beta_{m_n}}{\beta_{m_n}}
     \right\},
\]
then
\[
 P\left\{
   \mathcal C_{m_n}^{\mathrm{ordinal}}(c_{m_n})
   =\mathcal C_{m_n}^{\mathrm{CAW}}(\beta_{m_n})=\{M_1\}
   \right\}\ge\pi_n^{j_n}.
\]
The AIC-based thresholds are indexed by $m_n$, the sample
size at which those procedures are applied.
The relevant CAW level is $\beta_{m_n}$, which need not
equal $\alpha_n$ even when the two significance-level
sequences are identical.

For fixed AIC-based thresholds and $\alpha_n\to0$, taking
$j_n=1$ satisfies the threshold inequality eventually. Then
$m_n=n$ and the proof gives the same-sample event inclusion
\[
 \{\mathcal C_n^{\mathrm{UMCS}}(\alpha_n)=\{M_1\}\}
 \subseteq
 \{\mathcal C_n^{\mathrm{ordinal}}(c)
      =\mathcal C_n^{\mathrm{CAW}}(\beta)=\{M_1\}\}
\]
for all sufficiently large $n$. More generally, if $j_n$ grows,
$\pi_n\to1$ alone need not imply $\pi_n^{j_n}\to1$;
the additional condition $j_n(1-\pi_n)\to0$ is sufficient.
\section{Discrete counterexamples to qRIPR $e$-validity}\label{discrete_counters}
We give two examples demonstrating that convexity of the null natural-parameter set does not ensure the $e$-variable property, even when the observations are independent. Throughout, we use the characterization in~\eqref{valid_e_value_exp}.

\textbf{Binomial case.} Consider independent \(Y_i\sim\operatorname{Bin}(n,p_i)\), \(i=1,2\), with natural parameters \(\theta_i=\log\{p_i/(1-p_i)\}\). The joint log-partition function is
\[
A(\theta)=n\sum_{i=1}^2\log(1+e^{\theta_i}).
\]
Let \(\widehat\theta_{\mathcal{B}}=(0,0)\) and
\[
\Theta_0=
\left\{
(\theta_1,\theta_2):
\theta_1+\theta_2=2\log3,\;
\theta_1\in[0,2\log3]
\right\}.
\]
Since \(\theta_1+\theta_2\) is constant over \(\Theta_0\), minimizing \(B_A(\theta:\widehat\theta_{\mathcal{B}})\) is equivalent to minimizing \(A(\theta)\). Strict convexity and symmetry therefore imply that
\[
\widehat\theta_{\mathcal{B},\star}=(\log3,\log3).
\]
Taking \(\theta_0=(0,2\log3)\in\Theta_0\), we obtain
$$
A(\widehat\theta_{\mathcal{B}}+\theta_0-\widehat\theta_{\mathcal{B},\star})
-A(\widehat\theta_{\mathcal{B}})
-A(\theta_0)+A(\widehat\theta_{\mathcal B,\star})
=n\log(16/15)>0.
$$
Consequently, the corresponding likelihood ratio is not an $e$-variable for any \(n\ge1\), including the Bernoulli case \(n=1\).

\textbf{Poisson case.} Consider two independent random samples \(X_1,\ldots,X_n\) and \(Y_1,\ldots,Y_n\) from \(\operatorname{Pois}(e^{\theta_1})\) and \(\operatorname{Pois}(e^{\theta_2})\), respectively. The joint log-partition function is
\[
A(\theta)=n(e^{\theta_1}+e^{\theta_2}).
\]
Let \(\widehat\theta_{\mathcal{B}}=(\log2,\log2)\) and
\[
\Theta_0=
\{(u,-u):u\in[-\log2,\log2]\}.
\]
Minimizing \(B_A(\theta:\widehat\theta_{\mathcal{B}})\) over \(\Theta_0\) is equivalent to minimizing \(e^u+e^{-u}\), which yields
\[
\widehat\theta_{\mathcal{B},\star}=(0,0).
\]
Taking \(\theta_0=(\log2,-\log2)\in\Theta_0\), we obtain
$$
A(\widehat\theta_{\mathcal{B}}+\theta_0-\widehat\theta_{\mathcal{B},\star})
-A(\widehat\theta_{\mathcal{B}})
-A(\theta_0)+A(\widehat\theta_{\mathcal{B},\star})
=n/2>0.
$$
Thus, the corresponding likelihood ratio is not an $e$-variable for any \(n\ge1\).
\section{Proof of Theorem~\ref{thm:gaussian-qripr}}
\label{sec:proof-gaussian-qripr}
Write $\langle u,z\rangle=\langle u,z\rangle_{S^{-1}}$ and
$\|u\|^2=\|u\|_{S^{-1}}^2$ throughout. For an arbitrary $(m,v)\in C$,
put
\[
 z=b-a,\qquad h=m-b,\qquad \delta=t-s,\qquad w=v-t.
\]
The Gaussian KL objective is
\[
 K(m,v)
 =\dfrac12\left\{
 d\log\dfrac vs+\dfrac{ds+\|m-a\|^2}{v}-d
 \right\}.
\]
Differentiating gives
\[
 \nabla_m K(m,v)=\dfrac{S^{-1}(m-a)}v,
 \qquad
 \dfrac{\partial K}{\partial v}(m,v)
 =\dfrac{d(v-s)-\|m-a\|^2}{2v^2}.
\]
Since $K$ is differentiable and $(b,t)$ minimizes $K$ over the convex
set $C$, the first-order necessary optimality condition gives
\[
 \nabla K(b,t)^\top
 \begin{pmatrix}h\\w\end{pmatrix}\ge0.
\]
Multiplying by $2t^2>0$ yields
\begin{equation*}
 \Gamma(m,v)
 =2t\langle z,h\rangle+(d\delta-\|z\|^2)w
 \ge0.
\end{equation*}
Thus condition \eqref{eq:gaussian-quadratic-margin} is automatic
when $t\ge s$. Joint convexity of $K$ is not required for this argument.

We next establish integrability. Define
\[
 D=st+\delta v=t^2+\delta w.
\]
If $\delta\ge0$, then $D>0$ because $s,t,v>0$. If $\delta<0$,
write $r=s-t>0$. Condition \eqref{eq:gaussian-quadratic-margin} implies
\[
 2t\langle z,h\rangle-(dr+\|z\|^2)w\ge r\|h\|^2,
\]
and hence
\[
 w\le
 \dfrac{2t\langle z,h\rangle-r\|h\|^2}{dr+\|z\|^2}.
\]
Consequently,
\begin{align*}
 D=t^2-rw
 &\ge
 \dfrac{(dr+\|z\|^2)t^2-2rt\langle z,h\rangle+r^2\|h\|^2}
      {dr+\|z\|^2}\\
 &=
 \dfrac{drt^2+\|rh-tz\|^2}{dr+\|z\|^2}>0.
\end{align*}

Under $P_{m,v}$, the vector $Z=Y-b$ has distribution $N_d(h,vS)$.
The likelihood ratio is
\[
 T(Y)=
 \left(\dfrac ts\right)^{d/2}
 \exp\left\{
 -\dfrac{\delta}{2st}\|Z\|^2
 -\dfrac{\langle z,Z\rangle}{s}
 -\dfrac{\|z\|^2}{2s}
 \right\}.
\]
After multiplication by the density of $N_d(h,vS)$, the quadratic
and linear terms in $Z$ are
\[
 -\dfrac A2\|Z\|^2+\langle \ell,Z\rangle,
 \qquad
 A=\dfrac1v+\dfrac{\delta}{st}=\dfrac{D}{stv}>0,
 \qquad
 \ell=\dfrac hv-\dfrac zs.
\]
Completing the square and integrating therefore gives
\begin{align*}
 E_{P_{m,v}}[T(Y)]
 &=
 \left(\dfrac ts\right)^{d/2}(vA)^{-d/2} \exp\left\{
 \dfrac{\|\ell\|^2}{2A}
 -\dfrac{\|h\|^2}{2v}
 -\dfrac{\|z\|^2}{2s}
 \right\}\\
 &=
 \left(\dfrac{t^2}{D}\right)^{d/2}
 \exp\left\{
 \dfrac{w\|z\|^2-2t\langle z,h\rangle-\delta\|h\|^2}
      {2D}
 \right\}.
\end{align*}
The preceding moment identity holds whenever $D>0$,
whether or not the quadratic-margin condition
\eqref{eq:gaussian-quadratic-margin} holds.
Now
\[
 w\|z\|^2-2t\langle z,h\rangle=d\delta w-\Gamma(m,v).
\]
Setting $x=\delta w/t^2$, we have $D=t^2(1+x)>0$ and thus $x>-1$.
Taking logarithms and rearranging yields
\begin{equation*}
 \log E_{P_{m,v}}[T(Y)]
 =
 \dfrac d2\left\{-\log(1+x)+\dfrac{x}{1+x}\right\}
 -
 \dfrac{\Gamma(m,v)+\delta\|h\|^2}{2D}.
\end{equation*}
The first term is nonpositive because
$\log(1+x)\ge x/(1+x)$ for $x>-1$.
Condition \eqref{eq:gaussian-quadratic-margin} implies
$\Gamma(m,v)+\delta\|h\|^2\ge0$ in both cases
$\delta\ge0$ and $\delta<0$, so the second term is also nonpositive.
Therefore $E_{P_{m,v}}[T(Y)]\le1$ for every $(m,v)\in C$.
Finally, $P_\star\in\mathcal P_C$ and
\[
 E_{P_\star}[T(Y)]
 =\int_{\mathbb R^d}p_\star(y)\dfrac{q(y)}{p_\star(y)}\,dy
 =1.
\]
The supremum over $\mathcal P_C$ is consequently equal to one.

\section{Additional geometric properties of Gaussian qRIPR validity}
\label{sec:gaussian-geometry}
We retain the Gaussian family, the attained within-family
KL projection, and the notation of
Theorem~\ref{thm:gaussian-qripr}, but do not assume
the quadratic-margin condition
\eqref{eq:gaussian-quadratic-margin}.
Throughout this section, suppose that $t<s$, and write
\[
    r=s-t>0,
    \qquad
    c=\dfrac{sb-ta}{r},
    \qquad
    D=st-rv.
\]
For notational convenience, write
$\|z\|^2=z^\top S^{-1}z$ and define
\[
    M(m,v)
    =
    E_{P_{m,v}}
    \left[
        \dfrac{q(Y)}{p_\star(Y)}
    \right],
    \qquad
    g(m,v)=\log M(m,v).
\]
Completing the square in the Gaussian likelihood ratio gives
\[
    \dfrac{q(y)}{p_\star(y)}
    =
    \left(\dfrac{t}{s}\right)^{d/2}
    \exp\left\{
        -\dfrac{\|b-a\|^2}{2r}
        +\dfrac{r}{2st}\|y-c\|^2
    \right\}.
\]
Consequently, $M(m,v)$ is finite if and only if $D>0$.
On the integrability region $D>0$, define
\[
    u=\dfrac{st}{r}-v=\dfrac{D}{r}.
\]
Since $v>0$, the transformed variable satisfies
$0<u<st/r$.
Define the reparameterized function
\[
    \widetilde g(m,u)
    :=
    g\left(m,\dfrac{st}{r}-u\right).
\]
The exact Gaussian moment formula established in the
proof of Theorem~\ref{thm:gaussian-qripr} can then be
rewritten as
\begin{equation}
    \widetilde g(m,u)
    =
    d\log\left(\dfrac{t}{\sqrt{r}}\right)
    -\dfrac{\|b-a\|^2}{2r}
    -\dfrac{d}{2}\log u
    +\dfrac{\|m-c\|^2}{2u}.
    \label{eq:gaussian-geometric-logmoment}
\end{equation}

\subsection{Strict convexity and an exact vertex characterization}
To establish strict convexity of $g$ on its integrability
region, we first consider the reparameterized function
$\widetilde g$ in \eqref{eq:gaussian-geometric-logmoment}.
Its Hessian with respect to $(m,u)$ is
\[
    H(m,u)
    =
    \begin{pmatrix}
        \dfrac{S^{-1}}{u}
        &
        -\dfrac{S^{-1}(m-c)}{u^2}
        \\[8pt]
        -\dfrac{(m-c)^\top S^{-1}}{u^2}
        &
        \dfrac{d}{2u^2}
        +\dfrac{\|m-c\|^2}{u^3}
    \end{pmatrix}.
\]
For any $(\xi,\eta)\in\mathbb{R}^d\times\mathbb{R}$,
\[
    \begin{pmatrix}
        \xi\\
        \eta
    \end{pmatrix}^{\!\top}
    H(m,u)
    \begin{pmatrix}
        \xi\\
        \eta
    \end{pmatrix}
    =
    \dfrac{1}{u}
    \left\|
        \xi-\dfrac{\eta}{u}(m-c)
    \right\|^2
    +
    \dfrac{d\eta^2}{2u^2}.
\]
Since $u>0$ and $S$ is positive definite, this expression
is strictly positive whenever $(\xi,\eta)\neq(0,0)$.
Thus $H(m,u)$ is positive definite, establishing strict
convexity of $\widetilde g$. Since the transformation
$(m,v)\mapsto(m,st/r-v)$ is affine and invertible,
it follows that $g$ is strictly convex on its
integrability region
\[
    \mathcal{D}
    =
    \left\{
        (m,v)\in\mathbb{R}^d\times(0,\infty):
        st-rv>0
    \right\}.
\]
Convexity of $g$ yields an exact characterization
of the $e$-variable property when the null parameter
set is a compact polytope.
\begin{proposition}[Exact vertex characterization]
\label{prop:gaussian-vertex}
Suppose that $t<s$ and
\[
    C
    =
    \operatorname{conv}
    \{(m_1,v_1),\ldots,(m_J,v_J)\}
    \subseteq\mathbb{R}^d\times(0,\infty)
\]
is a compact polytope with vertices
$(m_j,v_j)$, $j=1,\ldots,J$.
Then $q/p_\star$ is an $e$-variable for $\mathcal{P}_C$
if and only if
\begin{equation}
    D_j=st-(s-t)v_j>0,
    \qquad
    g(m_j,v_j)\leq 0,
    \qquad j=1,\ldots,J,
    \label{eq:gaussian-vertex-condition}
\end{equation}
where
$
    g(m,v)
    =
    \widetilde g\left(m,\frac{st}{r}-v\right),
$
and $\widetilde g$ is given by
\eqref{eq:gaussian-geometric-logmoment}.

\end{proposition}
\begin{proof}
Necessity follows because every vertex belongs to $C$.
Conversely, suppose that
\eqref{eq:gaussian-vertex-condition} holds.
Since $D$ is affine in $v$, positivity of $D$ at every
vertex implies positivity throughout $C$.
Hence $C\subseteq\mathcal{D}$.
Every $(m,v)\in C$ can be expressed as
\[
    (m,v)
    =
    \sum_{j=1}^J\lambda_j(m_j,v_j),
    \qquad
    \lambda_j\geq0,
    \qquad
    \sum_{j=1}^J\lambda_j=1.
\]
By convexity of $g$,
\[
    g(m,v)
    \leq
    \sum_{j=1}^J\lambda_j g(m_j,v_j)
    \leq0.
\]
Consequently,
\[
    E_{P_{m,v}}
    \left[
        \dfrac{q(Y)}{p_\star(Y)}
    \right]
    =
    \exp\{g(m,v)\}
    \leq1,
    \qquad (m,v)\in C. \tag*{$\square$}
\]
\end{proof}
Proposition~\ref{prop:gaussian-vertex} reduces the
verification of the $e$-variable property over a
polytopal parameter set to finitely many evaluations
of the Gaussian moment formula.
Unlike the quadratic-margin condition, this
characterization is both necessary and sufficient.
\subsection{An extreme-point necessary condition}
Strict convexity of $g$ also yields a necessary
geometric condition for $e$-validity.
\begin{corollary}[Extreme-point necessary condition]
\label{cor:gaussian-extreme}
Let $C\subseteq\mathbb{R}^d\times(0,\infty)$ be convex,
and suppose that $t<s$.
If $q/p_\star$ is an $e$-variable for $\mathcal{P}_C$,
then $(b,t)$ is an extreme point of $C$.
In particular, if $C$ is a polytope, then $(b,t)$
must be one of its vertices.
\end{corollary}
\begin{proof}
Since
\[
    M(b,t)
    =
    E_{P_\star}
    \left[
        \dfrac{q(Y)}{p_\star(Y)}
    \right]
    =1,
\]
we have $g(b,t)=0$.
Suppose, for a contradiction, that $(b,t)$ is not
an extreme point of $C$. Then there exist distinct
points $z_1,z_2\in C$ and $\lambda\in(0,1)$ such that
\[
    (b,t)=\lambda z_1+(1-\lambda)z_2.
\]
Since $q/p_\star$ is an $e$-variable for $\mathcal{P}_C$,
we have $g(z_1)\leq0$ and $g(z_2)\leq0$.
Furthermore, $e$-validity implies that $C$ is contained
in the integrability region of $g$.
By strict convexity,
\[
    0=g(b,t)
    <
    \lambda g(z_1)+(1-\lambda)g(z_2)
    \leq0,
\]
which is a contradiction.
\end{proof}

The extreme-point condition is necessary but not
sufficient for $e$-validity.

\subsection{The quadratic-margin condition is not necessary}

The following example demonstrates that the exact
vertex characterization can establish $e$-validity
even when the quadratic-margin condition in
Theorem~\ref{thm:gaussian-qripr} fails.

\begin{example}
\label{ex:gaussian-triangle}
Consider the reference distribution $Q=N(-1,2)$
and the compact triangular parameter set
\[
    C
    =
    \operatorname{conv}
    \left\{
        (0,1),
        (0,1/2),
        (17/7,1/2)
    \right\}.
\]
Every $(m,v)\in C$ satisfies $m\geq0$ and $v\leq1$.
Since the Gaussian KL objective
\[
    K(m,v)
    =
    \dfrac{1}{2}
    \left\{
        \log\left(\dfrac{v}{2}\right)
        +\dfrac{2+(m+1)^2}{v}
        -1
    \right\}
\]
is strictly increasing in $m$ and strictly decreasing
in $v$ on this region, and since $(0,1)\in C$,
its unique minimizer over $C$ is $(b,t)=(0,1)$.
In particular, $t=1<2=s$. The integrability
condition $D=2-v>0$ holds throughout $C$, and
the log expectation is
\[
    g(m,v)
    =
    -\dfrac12\log(2-v)
    +
    \dfrac{m^2-2m+v-1}{2(2-v)}.
\]
Evaluating at the three vertices gives
        $g(0,1) =0$,
        $g(0,1/2) =-\frac12\log(3/2)-\frac16<0$,
        and $g(17/7,1/2) =\frac{53}{294} -\frac12\log(3/2)<0$.
Thus Proposition~\ref{prop:gaussian-vertex} establishes
the $e$-variable property throughout $C$.
However, at the vertex $(m,v)=(17/7,1/2)$,
\[
    \begin{aligned}
        \Gamma(m,v)-(s-t)(m-b)^2
        =
        2m+2(1-v)-m^2
        =-2/49<0.
    \end{aligned}
\]
Consequently, the quadratic-margin condition in
Theorem~\ref{thm:gaussian-qripr} is not satisfied,
even though the qRIPR likelihood ratio is an
$e$-variable for $\mathcal{P}_C$.
\end{example}
\section{Closed projection refinement}
\label{sec:closed-projection-proof}

\subsection{Proof of Proposition~\ref{prop:closed-projection}}
Let $I_0(P)=\{k\in[K]:P\in M_k\}$ denote the index set of
correct models, so that $\mathcal M_0=\{M_k:k\in I_0(P)\}$
is the corresponding set of model families. If $I_0(P)$ is
nonempty, then $P\in M_{I_0(P)}$ and
\[
 \max_{k\in I_0(P)}R_n(k)\le E_{I_0(P)}.
\]
Consequently,
\[
 E_P\left\{\max_{k\in I_0(P)}R_n(k)
       \;\middle|\;\mathcal F_{\mathcal B}\right\}\le1.
\]
Conditional Markov's inequality gives simultaneous coverage.
If $I_0(P)$ is empty, coverage is vacuous. Also, for every $k$,
\[
 T_n^{\mathrm{UMCS}}(k)\le R_n(k)\le E_{\{k\}},
\]
which proves the two set containments.

For completeness, let $g_{\mathcal A}$ be the true evaluation
density under some $P\in M_I$. Each baseline statistic with
$k\in I$ is bounded by
$q_{\mathcal B}(Y_{\mathcal A})/
g_{\mathcal A}(Y_{\mathcal A})$. The same bound therefore
applies to their maximum. Independence of the split, conditional
on any design being conditioned on, gives
\[
 E_P\left\{\dfrac{q_{\mathcal B}(Y_{\mathcal A})}
 {g_{\mathcal A}(Y_{\mathcal A})}
 \;\middle|\;\mathcal F_{\mathcal B}\right\}
 =\int_{\{g_{\mathcal A}>0\}}q_{\mathcal B}(y)\,d\mu_{\mathcal{A}}(y)\le1.
\]
This proves validity of the maximum-statistic fallback. A stronger
fallback, when its optimization is feasible, is
\[
 T_I=\dfrac{q_{\mathcal B}(Y_{\mathcal A})}
 {\sup_{P\in M_I}p_{\mathcal A,P}(Y_{\mathcal A})}.
\]
It too is bounded by $q_{\mathcal B}/g_{\mathcal A}$ under
$P\in M_I$ and dominates every $T_n^{\mathrm{UMCS}}(k)$,
$k\in I$. If all local tests are $T_I$, then
$\min_{I\ni k}T_I=T_n^{\mathrm{UMCS}}(k)$, since the
singleton intersection attains the lower bound. Baseline UMCS
is thus unchanged by closure using these local baseline tests.

\subsection{Individual and simultaneous projection coverage}
\label{sec:closed-projection-example}

The following example shows that individually valid qRIPR
statistics need not give simultaneous model-set coverage,
even when the reference is selected and fitted by the
training-likelihood rule in \eqref{eq:umcs-reference}.
It also illustrates that both containments in
Proposition~\ref{prop:closed-projection} can be strict.

Let
\[
  P_{\theta_1,\theta_2}
  =
  \operatorname{Bernoulli}(\theta_1)
  \otimes
  \operatorname{Bernoulli}(\theta_2),
  \qquad
  \Theta=[1/20,19/20],
\]
and consider the three candidate families
$$
    M_1
    =
    \{P_{1/2,\theta}:\theta\in\Theta\}, \quad
    M_2
    =
    \{P_{\theta,1/2}:\theta\in\Theta\}, \quad
    M_3
    =
    \{P_{\theta_1,\theta_2}:
        (\theta_1,\theta_2)\in\Theta^2\}.
$$
Suppose that
$Y_1,\ldots,Y_6$ are independent observations from
$P_0=P_{1/2,1/2}$, where
$Y_i=(Y_{i1},Y_{i2})$.
Take
\[
  \mathcal A=\{1,\ldots,5\},
  \qquad
  \mathcal B=\{6\},
  \qquad
  \alpha=1/20.
\]
All three candidates are correctly specified, so
$\mathcal M_0=\mathcal M=\{M_1,M_2,M_3\}$.

For every training outcome, the maximized training likelihood
under $M_3$ is $(19/20)^2$, whereas under either $M_1$ or $M_2$
it is $(1/2)(19/20)$.
Thus $M_3$ is selected as the reference model, without a tie.
Its training estimates are
\[
  \widehat\theta_{\mathcal B,j}
  =
  \begin{cases}
    19/20,&Y_{6j}=1,\\
    1/20,&Y_{6j}=0,
  \end{cases}
  \qquad j=1,2.
\]
The reference distribution of the evaluation observations is
\[
  Q_{\mathcal B}
  =
  P_{\widehat\theta_{\mathcal B,1},
     \widehat\theta_{\mathcal B,2}}^{\otimes5}.
\]

The product-Bernoulli KL divergence separates by coordinate.
Consequently, the projected evaluation distributions for
$M_1$, $M_2$ and $M_1\cap M_2$ are, respectively,
\[
  P_{1/2,\widehat\theta_{\mathcal B,2}}^{\otimes5},
  \qquad
  P_{\widehat\theta_{\mathcal B,1},1/2}^{\otimes5},
  \qquad
  P_{1/2,1/2}^{\otimes5}.
\]
The projection onto $M_3$ is $Q_{\mathcal B}$ itself.
All these projections are attained and have strictly positive
densities.

Define the evaluation agreement counts
\[
  C_j
  =
  \sum_{i=1}^{5}
  \mathbf 1\{Y_{ij}=Y_{6j}\},
  \qquad j=1,2,
\]
and write
\[
  e_j
  :=
  E_{\{j\}}
  =
  \dfrac{19^{C_j}}{10^5},
  \qquad j=1,2.
\]
The remaining distinct local projection statistics are
\[
  E_{\{3\}}=1,
  \qquad
  E_{\{1,2\}}=e_1e_2
  =
  \dfrac{19^{C_1+C_2}}{10^{10}}.
\]
Since $M_1,M_2\subseteq M_3$, adding the index $3$ does not
change either smaller family or their intersection.
Thus
\[
  E_{\{1,3\}}=e_1,
  \qquad
  E_{\{2,3\}}=e_2,
  \qquad
  E_{\{1,2,3\}}=e_1e_2.
\]

Each local statistic is conditionally $e$-valid throughout
its corresponding intersection family.
Indeed, for every $P\in M_1$,
\[
  C_1\mid Y_6
  \sim
  \operatorname{Binomial}(5,1/2),
\]
and hence
$$
    E_P(e_1\mid Y_6)
    =
    \dfrac{1}{2^5\,10^5}
    \sum_{c=0}^{5}\binom5c19^c
    =
    \dfrac{20^5}{2^5\,10^5}
    =1.
$$
The same argument establishes conditional $e$-validity of
$e_2$ for every $P\in M_2$.
Under $M_1\cap M_2=\{P_0\}$, the agreement counts are
conditionally independent, so
$E_{P_0}(e_1e_2\mid Y_6)=1$.
Finally, $E_{\{3\}}=1$ is valid throughout $M_3$.
Thus all local statistics satisfy the conditional-validity
requirement in Proposition~\ref{prop:closed-projection}.

At $\alpha=1/20$, the rejection threshold is $20$.
Since
\[
  \dfrac{19^4}{10^5}
  <20<
  \dfrac{19^5}{10^5},
\]
unclosed qRUMCS excludes $M_j$, $j=1,2$, exactly when
$C_j=5$, and always retains $M_3$.
Under $P_0$, conditional on every training outcome,
\[
  C_1,C_2
  \stackrel{\mathrm{ind}}{\sim}
  \operatorname{Binomial}(5,1/2).
\]
Therefore each smaller candidate has individual coverage
\[
  P_0\{M_j\in\mathcal C_6^{\mathrm{qRUMCS}}(1/20)
        \mid Y_6\}
  =
  \dfrac{31}{32}
  =
  0.96875,
  \qquad j=1,2,
\]
but simultaneous coverage is
$$
    P_0\{\mathcal M_0
          \subseteq
          \mathcal C_6^{\mathrm{qRUMCS}}(1/20)
          \mid Y_6\}
    =
    \left(\dfrac{31}{32}\right)^2
    =
    \dfrac{961}{1024}
    \approx0.93848
    <0.95.
$$
These probabilities do not depend on the training outcome,
so the same statements hold unconditionally.

For the closed refinement, the statistics of the two smaller
candidates reduce to
\[
  R_6(1)=\min\{e_1,e_1e_2\},
  \qquad
  R_6(2)=\min\{e_2,e_1e_2\}.
\]
Also, $R_6(3)\le E_{\{3\}}=1$, so $M_3$ remains in the
confidence set.
Since
\[
  \dfrac{19^8}{10^{10}}
  <20<
  \dfrac{19^9}{10^{10}},
\]
the closed refinement excludes $M_j$, $j=1,2$, exactly when
\[
  C_j=5
  \qquad\text{and}\qquad
  C_{3-j}\ge4.
\]
Consequently, at least one correct candidate is excluded
exactly when
\[
  (C_1,C_2)\in\{(5,4),(4,5),(5,5)\}.
\]
The total probability of these events is
$(5+5+1)/1024$, giving
$$
    P_0\{\mathcal M_0
          \subseteq
          \mathcal C_6^{\mathrm{ref}}(1/20)
          \mid Y_6\}
    =
    1-\dfrac{11}{1024}
    =
    \dfrac{1013}{1024}
    \approx0.98926.
$$

For comparison with baseline UMCS, define
\[
  u_c
  =
  \min\{19/20,\max\{1/20,c/5\}\},
  \qquad c=0,\ldots,5,
\]
and
\[
  a(c)
  =
  \dfrac{(19/20)^c(1/20)^{5-c}}
        {u_c^c(1-u_c)^{5-c}}.
\]
By symmetry of $\Theta$ about $1/2$, the maximized
evaluation likelihood contribution of an unrestricted
Bernoulli coordinate with agreement count $c$ is
$u_c^c(1-u_c)^{5-c}$.
It follows that
\[
  T_6^{\mathrm{UMCS}}(1)=e_1a(C_2),
  \qquad
  T_6^{\mathrm{UMCS}}(2)=e_2a(C_1).
\]
Here $a(c)\le1$, $a(5)=1$, and direct evaluation gives
\[
  \max_{0\le c\le4}a(c)
  =
  a(4)
  =
  \dfrac{19^4}{2^{18}}.
\]
If $C_j\le4$, then
$T_6^{\mathrm{UMCS}}(j)\le e_j<20$.
If $C_j=5$ and $C_{3-j}\le4$, then
\[
  T_6^{\mathrm{UMCS}}(j)
  \le
  \dfrac{19^9}{10^5\,2^{18}}
  \approx12.31
  <20.
\]
When $C_1=C_2=5$, both baseline statistics equal
$19^5/10^5>20$.
Thus baseline UMCS excludes either smaller candidate only
when both agreement counts equal five.
It always retains the selected reference model $M_3$.
Its simultaneous coverage is therefore
\[
  P_0\{\mathcal M_0
        \subseteq
        \mathcal C_6^{\mathrm{UMCS}}(1/20)
        \mid Y_6\}
  =
  \dfrac{1023}{1024}
  \approx0.99902.
\]

Both containments in
Proposition~\ref{prop:closed-projection} can be strict.
For example, suppressing the common confidence-level
argument $1/20$, the retained sets are
\[
  \begin{array}{c c c c}
    (C_1,C_2)
    &
    \mathcal C_6^{\mathrm{qRUMCS}}
    &
    \mathcal C_6^{\mathrm{ref}}
    &
    \mathcal C_6^{\mathrm{UMCS}}
    \\[3pt]
    (5,3)
    &
    \{M_2,M_3\}
    &
    \mathcal M
    &
    \mathcal M
    \\[3pt]
    (5,4)
    &
    \{M_2,M_3\}
    &
    \{M_2,M_3\}
    &
    \mathcal M .
  \end{array}
\]
These events have conditional probabilities $10/1024$ and
$5/1024$, respectively, under $P_0$.
Thus each containment is strict on an event of positive
probability, although the two strict containments are
illustrated by different events.

This example separates individual from simultaneous
projection coverage and illustrates the effect of closure
on the retained model set. Since every candidate is
correctly specified, it does not assess exclusion of
misspecified families.

\section{Gaussian regression projections}
\label{appendix_derivation_qripr_normal_linear_model}

Condition on the training sample and the design. Write
$Q=N_r(a,sI_r)$ for the reference distribution, with $s>0$,
and let the candidate family be
$\{N_r(X\beta,vI_r):\beta\in\mathbb R^p,\ v>0\}$.
Its Gaussian KL objective is
\[
    D_{\mathrm{KL}}\{N_r(a,sI_r),N_r(X\beta,vI_r)\}
    =
    \dfrac12\left\{
        r\log\dfrac vs
        +\dfrac{rs+\|a-X\beta\|^2}{v}-r
    \right\}.
\]
For each fixed $v$, least squares gives the unique fitted
mean $b=Ha$, where $H=XX^+$ is the orthogonal projector
onto $\operatorname{col}(X)$.
Writing $R=\|(I_r-H)a\|^2$, the remaining objective is
\[
    K(v)=\dfrac12\left\{
        r\log\dfrac vs+\dfrac{rs+R}{v}-r
    \right\},
    \qquad
    K'(v)=\dfrac{r(v-s)-R}{2v^2}.
\]
The derivative is negative below $s+R/r$ and positive
above it. Hence the projected variance is uniquely
$t=s+R/r$, proving \eqref{qripr_linear_model_values}.
A representing coefficient vector is $\beta_\star=X^+a$;
if $X$ has full column rank, this becomes
$(X^\top X)^{-1}X^\top a$.
When coefficients are not identifiable, the projected
mean and variance are still unique.
Finally, the candidate mean--variance set
$\operatorname{col}(X)\times(0,\infty)$ is convex and
$t\ge s$, so Theorem~\ref{thm:gaussian-qripr} supplies
the conditional $e$-variable property.

\section{Closed projection refinement for Gaussian regression}
\label{sec:closed-projection-regression}

Retain the notation of
Section~\ref{normal_linear_model_example}, and suppose that the
encompassing evaluation design has full column rank.
For $L\subseteq\{1,2,3\}$, let
\[
  \mathcal P_L
  =
  \left\{
    N_r(X_{\mathcal A,L}\beta,vI_r):
    \beta\in\mathbb R^{1+|L|},\ v>0
  \right\},
\]
where $X_{\mathcal A,L}$ includes an intercept.
In particular, $\mathcal P_\varnothing$ is the intercept-only
family and $M_k=\mathcal P_{J_k}$.

For every nonempty $I\subseteq[7]$, full column rank gives
\[
  \bigcap_{k\in I}M_k
  =
  \mathcal P_{\bigcap_{k\in I}J_k}.
\]
The distinct intersection families are therefore
$\mathcal P_L$, $L\subseteq\{1,2,3\}$.

Condition on the training sample and the design, and write the
reference distribution as
$Q_{\mathcal B}=N_r(a_{\mathcal B},s_{\mathcal B}I_r)$.
Let $H_L$ denote the orthogonal projector onto
$\operatorname{col}(X_{\mathcal A,L})$.
The projection onto $\mathcal P_L$ has parameters
\[
  b_L=H_La_{\mathcal B},
  \qquad
  t_L=s_{\mathcal B}
      +\dfrac{\|(I_r-H_L)a_{\mathcal B}\|^2}{r}.
\]
Define
\[
  E_n(L)
  =
  \dfrac{q_{\mathcal B}(Y_{\mathcal A})}
  {\varphi_r(Y_{\mathcal A};b_L,t_LI_r)},
\]
where $\varphi_r(\cdot;b,tI_r)$ denotes the density of
$N_r(b,tI_r)$.
Since $t_L\ge s_{\mathcal B}$, every local statistic is
conditionally $e$-valid by
Theorem~\ref{thm:gaussian-qripr}.

Every subset of $J_k$ occurs as the predictor set of an
intersection whose index set contains $k$.
Consequently, the closed statistic
reduces to
\[
  R_n(k)=\min_{L\subseteq J_k}E_n(L),
  \qquad k=1,\ldots,7.
\]
If $J_i\subseteq J_j$, the minimum defining $R_n(j)$ ranges
over a superset of the predictor subsets used for $R_n(i)$,
so $R_n(j)\le R_n(i)$.
Consequently, retaining $M_i$ implies retaining $M_j$,
establishing coherence under model inclusion.
The corresponding model confidence set is
\[
  \mathcal C_n^{\mathrm{ref}}(\alpha)
  =
  \left\{
    M_k\in\mathcal M:R_n(k)\le 1/\alpha
  \right\}.
\]

The seven statistics $E_n(J_k)$ are the original qRUMCS
statistics. The only additional projection is
\[
  b_\varnothing
  =
  \bar a_{\mathcal B}\mathbf 1_r,
  \qquad
  t_\varnothing
  =
  s_{\mathcal B}
  +\dfrac{\|a_{\mathcal B}
                -\bar a_{\mathcal B}\mathbf 1_r\|^2}{r},
  \qquad
  \bar a_{\mathcal B}
  =
  \dfrac{\mathbf 1_r^\top a_{\mathcal B}}r.
\]
Thus implementing the closed refinement requires only one additional projection statistic per replicate, followed by taking the minimum of the relevant intersection statistics for each candidate.
The intercept-only family is used as an intersection
hypothesis and is not added to the reported candidate collection.

\section{Additional results for Gaussian linear regression}
\label{sec:linear-simulation-details}

\subsection{Implementation and accepted datasets}
\label{sec:linear-simulation-implementation}
Each configuration uses $10^5$ accepted datasets, generated with
seed $20261231$ and independent random-number streams for the binary
covariate, Gaussian covariate and error.
The first $n/2$ observations are used for evaluation and the remainder
for training. Regression coefficients are fitted by Cholesky solves
and variances by residual sums of squares divided by the corresponding
sample size. All four methods are computed on the same accepted dataset
and split. The training reference is $M_7$, selected by maximized
training likelihood under the checks described below.

An auxiliary split with evaluation fraction $0.8435$ is used only
for fitting checks. Explicit full-rank checks on the
encompassing design in each portion of both splits supplement the
candidate-specific Cholesky checks. The code also requires $M_7$ to
maximize the training likelihood for both splits and checks that the
fitted training variances are finite and positive. The auxiliary training sample
is a subset of the half-split training sample. Consequently, the
acceptance event is measurable with respect to the full design and
half-split training responses; conditional $e$-validity of UMCS,
qRUMCS and the closed refinement is preserved. The accepted design
observations need not remain independent.

For $n=30,50,100,200$, obtaining $10^5$ accepted datasets required
$106614$, $100739$, $100002$ and $100000$ proposals, respectively.
All rejected proposals in this run failed the rank checks. The
explicit rank check prevents floating point roundoff from admitting
singular designs through the Cholesky checks. These are the checks for the experiment in
Section~\ref{normal_linear_model_example}; the implementation of
the comparison study in Section~\ref{subsec:comparison-existing}
is described separately in Supplementary
Section~\ref{sec:comparison-details}.

\subsection{Reported quantities and effect of closure}
Let $V_n=|\mathcal C_n\setminus\mathcal M_0|$.
We report the mean of $V_n$, simultaneous inclusion of
$\mathcal M_0=\{M_4,M_7\}$, and exact recovery
$\mathcal C_n=\mathcal M_0$. The reference distribution belongs
to $M_7$, so $T_n^{\mathrm{qRUMCS}}(7)=1$ and both qRUMCS and
the closed refinement retain $M_7$. Baseline UMCS also retains
its reference. For UMCS-pen,
$2\log T_n^{\mathrm{UMCSpen}}(7)\le5\log3<2\log20$,
so $M_7$ is retained for all four procedures in this configuration.
Simultaneous coverage therefore equals the inclusion frequency of
$M_4$. For $n=30,50,100,200$, exact recovery by the closed refinement
occurs in $12.636\%$, $43.280\%$, $84.454\%$ and $98.565\%$
of replicates, respectively.
This experiment measures the cost of closure in false-model
retention; the distinction between individual and simultaneous
coverage in general is illustrated in Supplementary
Section~\ref{sec:closed-projection-example}.

The fraction of the projection improvement preserved by closure is
\[
 \dfrac{\overline V_{\mathrm{UMCS}}-
                 \overline V_{\mathrm{Closed\ qRUMCS}}}
       {\overline V_{\mathrm{UMCS}}-
                 \overline V_{\mathrm{qRUMCS}}}.
\]
This is an empirical summary for the settings considered, not a
general efficiency bound. Paired Monte Carlo standard errors use
the replicate-level differences between the closed and individual
projection sets. They therefore account for their dependence.
For the entries in Table~\ref{tab:gaussian-summary}, estimated
Monte Carlo standard errors are at most $0.015$ percentage points
for coverage and $0.006$ for mean false-model retention.

\begin{figure}[t]
\centering
\includegraphics[width=\textwidth]{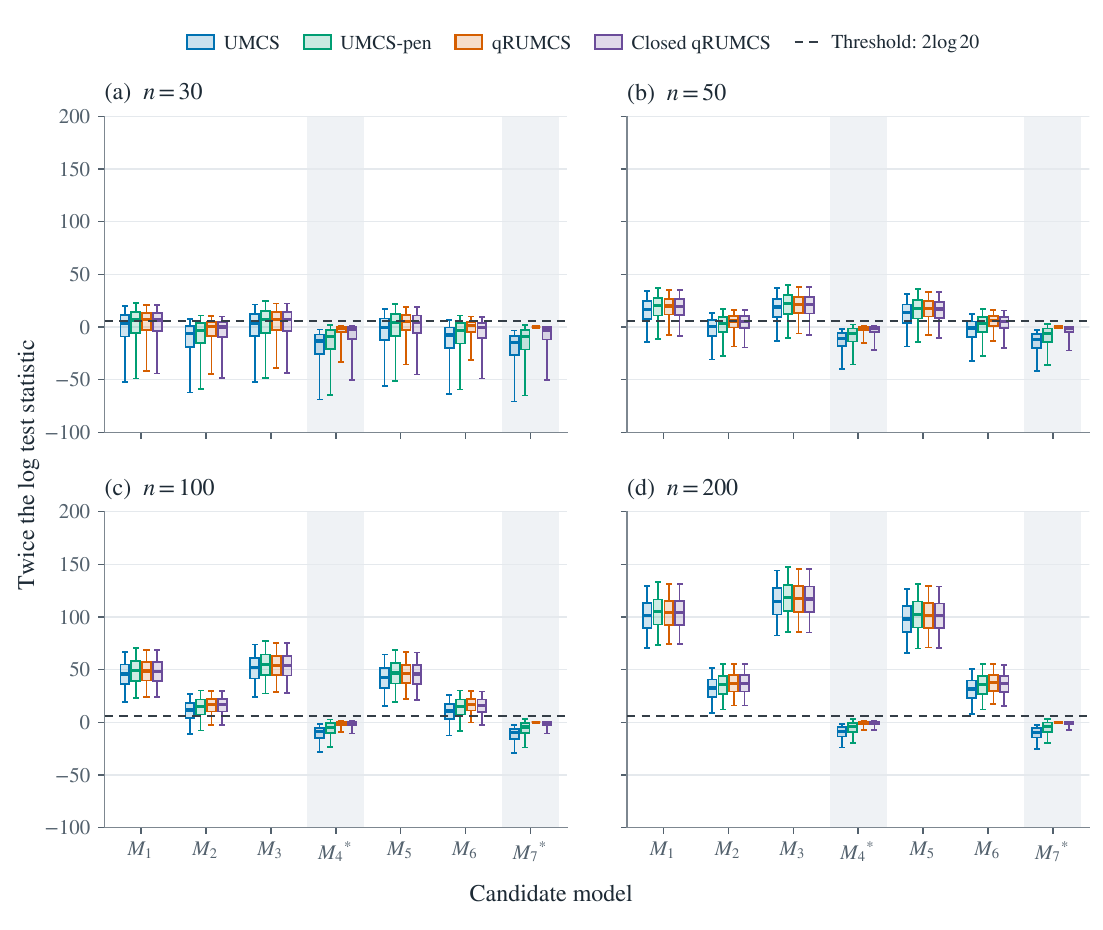}
\caption{Distributions of the Gaussian regression statistics for
(a) $n=30$, (b) $n=50$, (c) $n=100$ and (d) $n=200$.
For Closed qRUMCS the statistic is $2\log R_n(k)$;
for the other procedures it is the corresponding $2\log T_n(k)$.
Boxes span the interquartile range, with lines marking the medians;
whiskers mark the 5th and 95th percentiles, calculated from
$10^5$ accepted simulated datasets at each sample size.
Observations beyond the whiskers are omitted.
All four panels use the same vertical scale.
The dashed line marks the threshold $2\log20$;
a model is retained when its statistic does not exceed this threshold.
Grey shading and asterisks identify the correctly specified
model families $M_4$ and $M_7$.
All methods use $\alpha=0.05$, $\gamma=1/2$ and error variance $1/2$.
UMCS-pen counts the regression coefficients, including the intercept,
and the unknown error variance.}
\label{fig:gaussian-statistics}
\end{figure}

Table~\ref{tab:linear-retention} reports model-specific retention
frequencies corresponding to Table~\ref{tab:gaussian-summary}.
The paired summaries in Table~\ref{tab:gaussian-closure-effect}
quantify additional retention caused by closure, and
Figure~\ref{fig:gaussian-statistics} displays the distributions
of all four procedures' statistics.

\begin{table}[t]
\centering\small
\setlength{\tabcolsep}{3pt}
\renewcommand{\arraystretch}{1.10}
\begin{tabular}{rlrrrrrrr}
\toprule
 & & \multicolumn{2}{c}{Correct models} & \multicolumn{5}{c}{Misspecified models} \\
\cmidrule(lr){3-4}\cmidrule(lr){5-9}
$n$ & Method & $M_4$ & $M_7$ & $M_1$ & $M_2$ & $M_3$ & $M_5$ & $M_6$ \\
\midrule
30 & UMCS & 99.995 & 100.000 & 58.091 & 91.863 & 55.936 & 68.518 & 94.086 \\
 & UMCS-pen & 99.841 & 100.000 & 48.233 & 82.297 & 46.652 & 55.057 & 82.534 \\
 & qRUMCS & 99.937 & 100.000 & 45.946 & 80.844 & 44.828 & 51.628 & 80.298 \\
 & Closed & 99.949 & 100.000 & 47.707 & 81.679 & 46.431 & 55.853 & 84.597 \\
\addlinespace[4pt]
50 & UMCS & 99.993 & 100.000 & 22.029 & 73.344 & 19.590 & 29.719 & 77.647 \\
 & UMCS-pen & 99.802 & 100.000 & 17.018 & 59.602 & 15.248 & 21.154 & 59.725 \\
 & qRUMCS & 99.903 & 100.000 & 14.620 & 51.638 & 13.143 & 16.837 & 47.859 \\
 & Closed & 99.916 & 100.000 & 15.397 & 52.161 & 13.957 & 19.136 & 54.785 \\
\addlinespace[4pt]
100 & UMCS & 99.996 & 100.000 & 1.283 & 30.139 & 0.845 & 1.957 & 33.458 \\
 & UMCS-pen & 99.800 & 100.000 & 0.918 & 21.633 & 0.631 & 1.282 & 21.673 \\
 & qRUMCS & 99.915 & 100.000 & 0.662 & 14.642 & 0.438 & 0.773 & 12.036 \\
 & Closed & 99.918 & 100.000 & 0.688 & 14.662 & 0.479 & 0.908 & 15.314 \\
\addlinespace[4pt]
200 & UMCS & 99.998 & 100.000 & 0.009 & 3.587 & 0.004 & 0.011 & 4.139 \\
 & UMCS-pen & 99.789 & 100.000 & 0.007 & 2.402 & 0.002 & 0.009 & 2.455 \\
 & qRUMCS & 99.904 & 100.000 & 0.005 & 1.293 & 0.001 & 0.002 & 0.976 \\
 & Closed & 99.906 & 100.000 & 0.005 & 1.293 & 0.001 & 0.005 & 1.340 \\
\bottomrule
\end{tabular}
\caption{Model-retention frequencies (\%) in the Gaussian regression experiment. Each entry is the percentage of $10^5$ accepted datasets for which the indicated candidate is retained, with $\alpha=0.05$, $\gamma=1/2$ and error variance $1/2$. UMCS-pen counts the regression coefficients and unknown variance. Closed denotes Closed qRUMCS. The intercept-only family is used for closure but is not an additional reported candidate. A displayed value of 100.000 describes the simulated datasets.}
\label{tab:linear-retention}
\end{table}

\begin{table}[t]
\centering\small
\setlength{\tabcolsep}{5pt}
\renewcommand{\arraystretch}{1.10}
\begin{tabular}{rrrrrr}
\toprule
 & Mean added & Paired & Changed & Coverage gain & Gain \\
$n$ & false models & MCSE & sets (\%) & (percentage points) & preserved (\%) \\
\midrule
30 & 0.12723 & 0.00133 & 9.731 & 0.012 & 80.41 \\
50 & 0.11339 & 0.00119 & 9.513 & 0.013 & 85.51 \\
100 & 0.03500 & 0.00060 & 3.412 & 0.003 & 91.06 \\
200 & 0.00367 & 0.00019 & 0.368 & 0.002 & 93.29 \\
\bottomrule
\end{tabular}
\caption{Paired effects of the closed-testing adjustment across $10^5$ accepted datasets at each sample size. Mean added false models is Closed qRUMCS minus qRUMCS; its Monte Carlo standard error (MCSE) is computed from the replicate-wise difference. Changed sets measures the frequency of any difference between the two confidence sets. Coverage gain is the increase in simultaneous inclusion of $M_4$ and $M_7$. Gain preserved is the reduction in mean false retention from UMCS to Closed qRUMCS, expressed as a percentage of the reduction from UMCS to qRUMCS.}
\label{tab:gaussian-closure-effect}
\end{table}

\section{Additional details for the comparison study}
\label{sec:comparison-details}

\subsection{Confidence-set rules}
UMCS, qRUMCS and Closed qRUMCS use the same equal split,
with the first $n/2$ observations used for evaluation and
the remainder for training. UMCS and qRUMCS retain a model
when $2\log T_n(k)\le2\log20$; Closed qRUMCS uses
$2\log R_n(k)\le2\log20$ and the intersection projections
of Section~\ref{sec:closed-projection-regression}.
The intercept-only family is used for closure but is not
an additional reported candidate.
CAW retains the shortest prefix of the descending Akaike
weight ordering whose cumulative weight is at least
$0.95$. Ordinal AIC retains models satisfying
$\Delta\mathrm{AIC}_k\le5.5$, and ER retains those with
$\exp(-\Delta\mathrm{AIC}_k/2)>1/8$. The latter is
equivalent to $\Delta\mathrm{AIC}_k<2\log8\approx4.159$.
Thus ordinal AIC and ER use two different thresholds
within the same class of rules. Their thresholds do not
constitute a common frequentist $95\%$ coverage calibration.

\subsection{$F$-testing benchmark}
We implement the $F$-testing variable-selection confidence set
of \citet{9d64ee27-57e3-3f61-9bf4-fc3e0e317bd6} on the
seven candidate models, comparing $M_k$, $k=1,\ldots,6$,
with $M_7$ using all observations. Let $\mathrm{RSS}_k$ be
the residual sum of squares and $r_k$ the rank of the
full-sample design matrix, including the intercept. Define
\[
 F_k=
 \dfrac{(\mathrm{RSS}_k-\mathrm{RSS}_7)/(r_7-r_k)}
       {\mathrm{RSS}_7/(n-r_7)}.
\]
We retain $M_k$ when $F_k$ does not exceed the $0.95$
quantile of $F_{r_7-r_k,n-r_7}$, and always retain $M_7$.
The full-sample design of $M_7$ has rank four in every dataset; hence
the numerator degrees of freedom are $(2,2,2,1,1,1)$ and
the denominator degrees of freedom are $n-4$. These ranks
count regression coefficients, including the intercept,
but not the unknown variance. We report the full retained
candidate set, without a lower-boundary reduction or a
multiplicity adjustment.

\subsection{Bootstrap implementations}
MAC is computed with the \texttt{maclogp} package using
AIC, $\alpha=0.05$ and $B=100$ parametric bootstrap
resamples per dataset. Bootstrap responses are generated
from the fitted AIC-minimizing model conditional on the
observed covariates. The bootstrap rank distribution of
that originally selected model determines the number of
highest-ranked original-data models retained.
MCS uses \texttt{estMCS.reg} in the R package
\texttt{modelconf}, with $B=100$ moving-block bootstrap
resamples and block length $5$. We use its AIC-based
in-sample regression output and retain models with
adjusted \texttt{AIC\_pval} greater than $0.05$.
The package's information criterion uses its estimated
effective degrees of freedom.

\subsection{Fitting checks and shared datasets}
The original dataset-generation code used Cholesky solves.
Proposed datasets were regenerated unless the design
cross-product matrices passed the Cholesky checks on both
portions of the half split and an auxiliary split with
evaluation fraction $0.8435$. For both splits, the code
also checked that $M_7$ maximized the training likelihood,
as holds almost surely under nesting, full-rank designs
and continuous Gaussian errors. Only the half-split UMCS
procedures are reported here.

The effect of this screening is most pronounced at small
sample sizes. For example, at $n=30$, the auxiliary training
subsample contains only five observations. The probability
that the binary covariate is constant within this subsample
is $2(1/2)^5=0.0625$, in which case the corresponding design
matrix is rank-deficient. Thus, the screening changes the
joint distribution of the accepted covariate design,
particularly at small sample sizes.
Under screening based on exact matrix rank, the acceptance event is invariant under interchanging zeros and ones in the binary covariate. Consequently, by symmetry, the marginal Bernoulli$(1/2)$ distribution of each binary covariate observation is preserved, although their joint distribution is altered.

The completed comparison uses the saved accepted datasets,
without discarding or replacing any observations or reapplying
the auxiliary screen. F-VSCS and the three UMCS procedures
are computed using QR fits; the UMCS likelihood variances use residual
sums of squares divided by the relevant sample size.
Floating point roundoff in the original Cholesky checks admitted
five datasets with a constant binary covariate in the evaluation
half and one in the training half, all at $n=30$.
The redundant column is removed for fitting, retaining all
candidate labels. In the training case, the binary coefficient
is set to zero and its contribution absorbed into the intercept;
identical training mean spaces are fitted once, and the fixed
first-maximizer rule selects $M_6$. All other references are
$M_7$. For the evaluation cases, the predictor-subset closure
calculation remains valid, with duplicate mean spaces.
The available archived UMCS and qRUMCS model-retention counts
are reproduced exactly. The CAW, ordinal AIC, ER, MAC and MCS
results are unchanged.

All procedures receive the same accepted dataset within
each replicate. The reported performance therefore
averages over the distribution of accepted datasets.
For the half-split procedures, the acceptance event is
measurable with respect to the full design and the
training responses: the auxiliary training sample is
a subset of the half-split training sample.
Conditional $e$-validity of UMCS and the projection statistics,
and the closed-testing simultaneous-coverage argument,
are therefore preserved after screening. The usual
fixed-design $F$ calibration does not by itself establish
exact coverage conditional on response-dependent screening;
the reported $F$-VSCS performance is empirical under the
accepted-dataset distribution.

\subsection{Reported quantities}
Coverage in the figures is the empirical inclusion frequency
of $M_4$, and size is the average number of retained candidates.
F-VSCS, UMCS, qRUMCS and Closed qRUMCS retain $M_7$ in every
recorded replicate, so their empirical $M_4$ inclusion and
simultaneous inclusion of $\{M_4,M_7\}$ coincide in this
experiment. This equality need not hold for the other
comparison procedures.

Each configuration uses $10^5$ independent accepted datasets.
Estimated pointwise Monte Carlo standard errors for the
reported $M_4$ inclusion frequencies are at most $0.070$
percentage points. Error bars are omitted for legibility.

At variance $1$ and $n=100$, the mean numbers of misspecified
models retained are $1.61086$, $0.83246$ and $0.93253$ for
UMCS, qRUMCS and Closed qRUMCS. Thus closure preserves
$87.14\%$ of the projection reduction in mean false-model
retention, with a range of $69.52\%$--$95.89\%$ across the
grid. F-VSCS retains $0.00709$ misspecified models on average
at this configuration, and its $M_4$ inclusion frequencies
range from $94.841\%$ to $95.128\%$ across the grid.
Since total set size also reflects retention of correct models,
smaller sets should be interpreted together with coverage.

The exact-recovery indicators of qRUMCS and Closed qRUMCS
differ on only five of the $1.8$ million datasets, each because
closure adds a misspecified model to a qRUMCS exact recovery.
Their exact-recovery frequencies differ by at most $0.001$
percentage point per configuration. This does not mean their
retained sets are identical: those sets differ in $8.995\%$
of replicates at variance $1$ and $n=100$.

\begin{figure}[t]
\centering
\includegraphics[width=\textwidth]{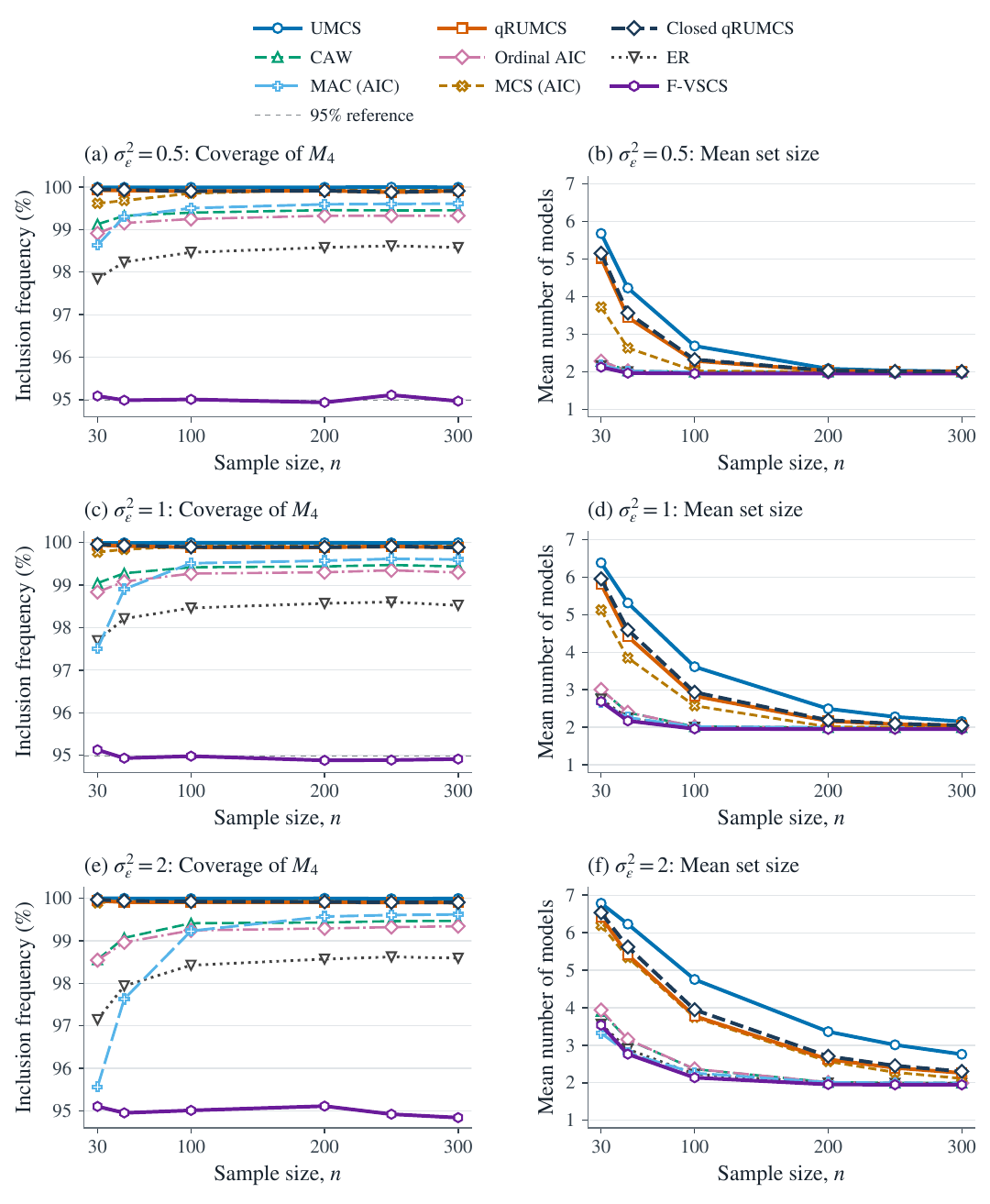}
\caption{Empirical inclusion frequency of $M_4$ (left
column) and mean number of retained models (right column)
for error variances $\sigma_\varepsilon^2=0.5$, $1$ and
$2$ (top to bottom). Each point summarizes $10^5$
accepted datasets. Horizontal reference lines mark $95\%$;
axis limits are fixed within each column. The three UMCS
procedures use the same equal split; the remaining methods
use the full sample. MAC and MCS use their AIC-based
implementations.}
\label{fig:comparison-all-noise}
\end{figure}

\subsection{Simultaneous coverage and exclusion of
misspecified models}
\label{sec:simultaneous-comparison}

Since both $M_4$ and $M_7$ are correctly specified,
we additionally examine their simultaneous inclusion
frequency and the mean number of misspecified models retained.
These quantities assess performance relative to the target
of UMCS, rather than the potentially different inferential
targets of the comparison procedures.

\begin{table}[htbp]
\centering
\begin{tabular}{lrrrr}
\toprule
& \multicolumn{3}{c}{Inclusion frequency (\%)} & \\
\cmidrule(lr){2-4}
Method & $M_4$ & $M_7$ & Both & Mean false models retained \\
\midrule
UMCS          & 99.997 & 100.000 & 99.997 & 4.782 \\
qRUMCS        & 99.941 & 100.000 & 99.941 & 4.424 \\
Closed qRUMCS & 99.967 & 100.000 & 99.967 & 4.533 \\
F-VSCS        & 95.104 & 100.000 & 95.104 & 1.588 \\
MAC (AIC)     & 95.563 &  86.085 & 81.804 & 1.504 \\
MCS (AIC)     & 99.888 &  99.958 & 99.847 & 4.196 \\
\bottomrule
\end{tabular}
\caption{Empirical inclusion frequencies of the correctly
specified models $M_4$ and $M_7$, their simultaneous inclusion
frequency (Both), and the mean number of misspecified models
retained, for $n=30$ and error variance
$\sigma_\varepsilon^2=2$.
Results are based on $10^5$ accepted datasets.}
\label{tab:simultaneous-comparison}
\end{table}

Table~\ref{tab:simultaneous-comparison} illustrates the
distinction between marginal and simultaneous inclusion.
For example, MAC retains $M_4$ in $95.563\%$ of replicates,
but both correct models in only $81.804\%$.
The corresponding frequencies coincide for F-VSCS and the
three UMCS procedures because $M_7$ is always retained.
These comparisons are descriptive and do not imply that
competing procedures fail to achieve their respective
inferential objectives.

\section{Probability bounds for the survival example}
\label{sec:survival-recovery-bounds}

Consider the geometric censoring design
\eqref{censoring_geometric}, with independent subjects,
$0<\eta<1$, $p_1=11$, $p_2=1$, and the exponential rate
fitted over $[1,2]$. Use the same odd--even split and MLE
fitting conventions as in the main text, with
$\alpha=0.05$ and ordinal cutoff $c=2$.
For $\mathcal S\in\{\mathcal A,\mathcal B\}$, write
\[
 D_{\mathcal S}=\sum_{i\in\mathcal S}\delta_i,
 \qquad
 D=D_{\mathcal A}+D_{\mathcal B},
 \qquad
 x_N=\dfrac72\eta(1-2^{-N}).
\]
Every censoring time is at most $b$, so the survival probability
up to censoring is $\exp(-\eta\tau_i)$. The two halves have
the same total administrative follow-up, giving
\[
 P_\eta(D_{\mathcal A}=0)
 =P_\eta(D_{\mathcal B}=0)=e^{-x_N},
 \qquad P_\eta(D=0)=e^{-2x_N}.
\]
On $\{D=0\}$, each half contains a subject followed to $b$.
Consequently, every early hazard interval has positive exposure,
and all fitted early hazards are uniquely zero.
On the event \(\{D=0\}\), the observed data coincide with those under \(\eta=0\), so the three likelihood contrasts in Proposition~\ref{sufficient_conditions_for_umcs_better} take the same values as in the zero-hazard calculation.
For $N\ge3$ this yields
$\{D=0\}\subseteq\mathcal O_{2N}$ and establishes
\eqref{eq:survival-opposition-lower-bound}.

For an upper bound, independence of the two subsamples gives
\[
 P_\eta\{D_{\mathcal B}=0,\ D_{\mathcal A}\ge1\}
 =e^{-x_N}(1-e^{-x_N}).
\]
On this event, the maximized training log likelihood is zero
under $M_1$ and strictly negative under $M_2$.
Thus $M_1$ is selected as the reference, with all fitted early
hazards equal to zero. An evaluation failure then has zero
reference likelihood. The maximized evaluation likelihoods
under both candidates are positive almost surely, so both UMCS
statistics equal zero and both candidates are retained.
Hence
\[
 P_\eta\{\mathcal C_{2N}^{\mathrm{UMCS}}(0.05)=\{M_1\}\}
 \le1-e^{-x_N}(1-e^{-x_N}),\qquad N\ge1.
\]
Together with \eqref{eq:survival-opposition-lower-bound}, this gives
\[
 e^{-2x_N}
 \le P_\eta(\mathcal O_{2N})
 \le P_\eta\{\mathcal C_{2N}^{\mathrm{UMCS}}(0.05)=\{M_1\}\}
 \le1-e^{-x_N}(1-e^{-x_N}),\qquad N\ge3.
\]
In particular,
\[
 \liminf_{N\to\infty}P_\eta(\mathcal O_{2N})
 \ge e^{-7\eta}>0,
\]
whereas
\[
 \limsup_{N\to\infty}
 P_\eta\{\mathcal C_{2N}^{\mathrm{UMCS}}(0.05)=\{M_1\}\}
 \le1-e^{-7\eta/2}(1-e^{-7\eta/2})<1.
\]
Thus positive early hazards permit a nonvanishing probability
of opposing singleton sets, while the MLE-based UMCS
exact-recovery probability remains bounded away from one
under this geometric design.

\end{document}

%% file: macros.tex




\def\half{{\textstyle{1\over 2}}}
\def\third{{\textstyle{1\over 3}}}
\def\quarter{{\textstyle{1\over 4}}}
\def\sixth{{\textstyle{1\over 6}}}
\def\frac#1#2{{\textstyle{#1\over#2}}}
\def\Beta{{\rm B}}
\def\dif{{\mathrm{d}}}
\def\argmin{{\rm argmin}}  
\def\diag{{\rm diag}}  
\def\mod{{\rm mod}}  
\def\tr{{\rm tr}}
\def\sign{{\rm sign}}
\def\ow{{\rm otherwise}}
\def\rest{{\rm rest}}  
\def\obs{{\rm obs}}  
\def\endex{{\hfill{\color{red}$\bullet$}\medskip}}
\def\Endex{{\hfill{$\bullet$}\medskip}}

\def\redbf#1{{\color{red}\bf #1}}%
\def\red#1{{\color{red} #1}}%
\def\blue#1{{\color{blue} #1}}%
\def\green#1{{\color{green} #1}}%
\def\white#1{{\color{black} #1}}%
\def\b#1{{\color{red}\bf #1}}%

\def\source#1{{\tiny(Source: #1)}}

\newcommand{\D}[1]{\mathrm{d}{#1}}
\newcommand{\sD}[1]{\,\mathrm{d}{#1}}

\def\dfres{{{\rm df}_{\rm res}}}


\def\Natural{\mathbb{N}}
\def\Natural{\mathbb{N}}
\def\Integer{\mathbb{Z}}
\def\Real{\mathbb{R}}
\def\Rational{\mathbb{Q}}
\def\Imaginary{\mathbb{I}}
\def\Complex{\mathbb{C}}
\def\Disk{\mathbb{D}}
\def\bbE{\mathbb{E}}
\def\bbQ{\mathbb{Q}}
\def\bbP{\mathbb{P}}

\def\bi{\begin{itemize}}
\def\ei{\end{itemize}}
\def\bd{\begin{description}}
\def\ed{\end{description}}
\def\ben{\begin{enumerate}}
\def\een{\end{enumerate}}
\def\bv{\begin{verbatim}}
\def\ev\end{verbatim}

\def\bth{{$b{\rm th}$ }}
\def\cth{{$c{\rm th}$ }}
\def\dth{{$d{\rm th}$ }}
\def\fth{{$f{\rm th}$ }}
\def\gth{{$g{\rm th}$ }}
\def\hth{{$h{\rm th}$ }}
\def\ith{{$i{\rm th}$ }}
\def\jth{{$j{\rm th}$ }}
\def\kth{{$k{\rm th}$ }}
\def\lth{{$l{\rm th}$ }}
\def\mth{{$m{\rm th}$ }}
\def\nth{{$n{\rm th}$ }}
\def\pth{{$p{\rm th}$ }}
\def\rth{{$r{\rm th}$ }}
\def\sth{{$s{\rm th}$ }}
\def\tth{{$t{\rm th}$ }}
\def\uth{{$u{\rm th}$ }}
\def\vth{{$v{\rm th}$ }}
\def\wth{{$w{\rm th}$ }}

\def\calA{{\mathcal A}}
\def\A{{\calA}}
\def\calB{{\mathcal B}}
\def\B{{\calB}}
\def\calC{{\mathcal C}}
\def\calD{{\mathcal D}}
\def\calE{{\mathcal E}}
\def\F{{\mathcal F}}
\def\G{{\mathcal G}}
\def\calG{{\G}}
\def\H{{\mathcal H}}
\def\calH{{\mathcal H}}
\def\IG{{\mathcal IG}}
\def\cI{{\mathcal I}}
\def\cP{{\mathcal P}}
\def\calJ{{\mathcal J}}
\def\calK{{\mathcal K}}
\def\calL{{\mathcal L}}
\def\calM{{\mathcal M}}
\def\calN{{\mathcal N}}
\def\N{{\calN}}
\def\calP{{\mathcal{P}}}
\def\calQ{{\mathcal{Q}}}
\def\calO{{\mathcal{O}}}
\def\calo{{\mathcal{o}}}
\def\calS{{\mathcal{S}}}
\def\calI{{\mathcal{I}}}
\def\calR{{\mathcal R}}
\def\RV{{\rm RV}}
\def\calT{{\mathcal T}}
\def\calU{{\mathcal U}}
\def\calV{{\mathcal V}}
\def\calW{{\mathcal W}}
\def\calX{{\mathcal X}}
\def\calY{{\mathcal Y}}
\def\calZ{{\mathcal Z}}
\def\W{{\mathcal W}}
\def\U{{\Upsilon}}
\def\f{\frac}
\def\l{{\lambda}}
\def\d{{\delta}}
\def\bX{{\bar X}}
\def\s{{\sigma}}
\def\p{{\partial}}
\def\p{{d}}
\def\v{{\varepsilon}}
\def\dis{{\displaystyle}}
\def\a{{\alpha}}
\def\b{{\beta}}
\def\hash{{\#}}
\def\bar#1{{\overline{#1}}}
\def\hat#1{{\widehat{#1}}}
\def\barY{{\overline{Y}}}
\def\barX{{\overline{X}}}
\def\barZ{{\overline{Z}}}
\def\barx{{\overline{x}}}
\def\bary{{\overline{y}}}
\def\barz{{\overline{z}}}
\def\T{{ \mathrm{\scriptscriptstyle T} }}
\def\mT{{ -\mathrm{\scriptscriptstyle T} }}
\newcommand{\indep}{\perp\!\!\!\perp}
\newcommand{\nindep}{\perp\!\!\!\perp\!\!\!\!\!\!/\;\;}

\newcommand{\med}{{\rm med}}
\newcommand{\card}{{\rm card}}
\newcommand{\Splus}{\textsc{S-Plus}\ }


\def\b#1{{\color{red}\bf #1}}%

\def\rmi{{\rm i}}
\def\pr{{\rm Pr}}
\def\Pr{\pr}
\def\E{{\rm E}}
\def\Ev{{\rm Ev}}
\def\var{{\rm var}}
\def\cov{{\rm cov}}  
\def\corr{{\rm corr}}  
\def\Estar{{\rm E^*\thinspace}}
\def\varstar{{\rm var^*\thinspace}}
\def\covstar{{\rm cov^*\thinspace}}  
\def\median{{\rm median}}  
\def\cum{{\rm cum}}
\def\IMSE{{\rm IMSE}}  
\def\AIC{{\rm AIC}}  
\def\BIC{{\rm BIC}}  
\def\NIC{{\rm NIC}}  
\def\AICc{{\rm AIC_c}}  
\def\TIC{{\rm TIC}}  
\def\CLIC{{\rm CLIC}}  
\def\CV{{\rm CV}}  
\def\GCV{{\rm GCV}}  
\def\IQR{{\rm IQR}}  
\def\MAD{{\rm MAD}}  
\def\Lik{{L}}
\def\logL{{\ell}}
\def\RLik{{\rm RL}}
\def\logLp{{\ell_{\rm p}}}

\def\Dto{{\ {\buildrel D\over \longrightarrow}\ }}
\def\Pto{{\ {\buildrel P\over \longrightarrow}\ }}
\def\rto{{\ {\buildrel r\over \longrightarrow}\ }}
\def\2to{{\ {\buildrel 2\over \longrightarrow}\ }}
\def\Wto{{\ {\buildrel W\over \longrightarrow}\ }}
\def\psto{{\ {\buildrel \rm{p.s.}\over \longrightarrow}\ }}
\def\asto{{\ {\buildrel \rm{a.s.}\over \longrightarrow}\ }}
\def\vto{{\ {\buildrel \rm{v}\over \longrightarrow}\ }}
\def\iid{{\ {\buildrel \rm{iid}\over \sim}\ }}
\def\ind{{\ {\buildrel \rm{ind}\over \sim}\ }}
\def\dotsim{{\ {\buildrel \cdot\over \sim}\ }}
\def\Deq{{\ {\buildrel {\rm D}\over =}\ }}
\def\Eoneton{{$E_1,\ldots,E_n$}}
\def\I1ton{{$I_1,\ldots,I_n$}}
\def\X1ton{{$X_1,\ldots,X_n$}}
\def\Y1ton{{$Y_1,\ldots,Y_n$}}
\def\Z1ton{{$Z_1,\ldots,Z_n$}}
\def\R1ton{{$R_1,\ldots,R_n$}}
\def\e1ton{{$e_1,\ldots,e_n$}}
\def\t1ton{{$t_1,\ldots,t_n$}}
\def\x1ton{{$x_1,\ldots,x_n$}}
\def\y1ton{{$y_1,\ldots,y_n$}}
\def\z1ton{{$z_1,\ldots,z_n$}}

\def\np{{\newpage}}
\def\gap{{\vskip 0.3in}}
\def\etal{{\sl et al.}} 
\def\pound{{\it \$}}
\def\apriori{{\sl a priori }}
\def\examfoot{{\vfill\hfill{\bf Turn over}\eject}}
\def\newtransparency{{\newpage}}
\def\Section{{Section~}}
\def\Sections{{Sections~}}
\def\Pvalue{{P-value}}
\def\Pvalues{{P-values}}
\def\pvalue{{P-value}}
\def\pvalues{{P-values}}

\def\report#1{{\newpage\centerline{\bf #1}\smallskip}}


\def\redbf#1{{\color{red}\bf #1}}%
\def\Defn{\redbf{Definition:\ }}%
\def\Thm#1{\redbf{Theorem #1:\ }}%
\def\Ex#1{\redbf{Example #1:\ }}%
\def\Note{\redbf{Note:\ }}%
\def\Exercise#1{\redbf{Exercise #1:\ }}%
\def\Ill{\redbf{Illustration:\ }}%
\def\endex{{\hfill\redbf{$\bullet$}\smallskip}}
\def\calP{{\mathcal{P}}}
\def\calS{{\mathcal{S}}}
\def\calI{{\mathcal{I}}}
\def\eme{{\`eme}}
\def\ere{{\`ere}}
\def\picbox#1#2#3{{\centerline{\psfig{figure=#1,height=#2pc,angle=#3}}}}%
\def\pic#1#2#3{{\centerline{\includegraphics[height=#2pc,angle=#3]{#1}}}}%
\def\tt#1{{\texttt{#1}}}
\def\Der#1{\textbf{D#1}}

\def\signedAD{
\vspace{-2.25cm}
\includegraphics[width=5.5cm]{/Users/davison/Dropbox/Originals/TeXACD/ADsignature}}

\def\signedA{
\vspace{-1.8cm}\hspace{8.5cm}
\includegraphics[width=4cm]{/Users/davison/Dropbox/Originals/TeXACD/Asignature}}